# The oscillator hydra: collective frequency memory near the Hopf threshold

**Juan Bisquert**

Instituto de Tecnología Química (ITQ), Consejo Superior de Investigaciones Científicas-Universitat Politècnica de València, 46022, Valencia, Spain.

Email: jbisquer@itq.upv.es

## Abstract

A memory must maintain its state, but it must also respond to a new signal. In a network of oscillators these two properties are normally opposed, because the active oscillator keeps the others far from the threshold of oscillation. In this work we propose a model of the oscillator hydra, a set of oscillators coupled by a common material reservoir. The reservoir responds to the intensity of all the oscillations and modifies their threshold. In the regime of strong feedback, within its range of stability, the reservoir sustains one oscillator at a small amplitude that is unstable for a fixed state of the reservoir, and it brings the silent oscillators close to the Hopf bifurcation. When the active oscillator is removed in the simulations, another one takes its place, and the network recovers the state with a single active oscillator. The network remembers a frequency, and a weak input is able to replace it. Our calculations predict that, for a long resonant input, the minimum amplitude decreases by a factor of 40. A moderate noise enables an input below this minimum to replace the memory with high probability, in an effect similar to stochastic resonance. The cost is a slower response and a lower tolerance to dispersion and strong noise. These results indicate a route to combine memory and sensitivity in electrochemical oscillators that share the same ions.

# 1. Introduction

An active oscillator can store a frequency, and a silent oscillator that is close to the threshold of oscillation can detect a weak signal. In this paper we show that a set of oscillators in contact with a common material reservoir realizes the two functions at the same time. One oscillator remains active and stores a frequency, while the reservoir places all the others next to the threshold. Then a weak input of finite duration can change the stored frequency.

The coupling of oscillators is normally realized by a resistance or a capacitor that connects two devices, and a usual result is synchronization. Networks of this type are investigated for unconventional computing [1]. Here the oscillators have no direct connection. They modify the state of a reservoir, and the state of the reservoir changes the properties of all of them. The motivation is a set of organic electrochemical transistors in one electrolyte, in which the ions are shared by the whole array [2]. The interaction through a common medium has been studied mainly for the exchange of the oscillating variable [3]. We analyze a reservoir that responds to the intensity of the oscillations, so that oscillators of very different frequencies can interact. It must not be confused with the reservoir of reservoir computing.

The memory of frequency is known in multimode circuits since the work of Edson [4,5], and the competition and switching of modes are well understood in lasers [6,7]. The sensitivity close to a Hopf bifurcation is used by the ear [8,9]. It is enhanced in groups of coupled oscillators [10], and it has been observed in an oscillator based on a thyristor [11]. In a network the two properties are normally in conflict, because the active oscillator moves the others away from the threshold. Edson already observed that a strong signal is required to change the frequency while his system is oscillating, and that a weak signal is sufficient when the system is started from rest [4].

We show that a reservoir with a strong response mitigates this conflict. It maintains the active oscillator in a state of small amplitude that is unstable for an isolated device, and all the network remains next to the threshold. The control of such unstable states is known for an external feedback [12,13] and for bistable electrodes at constant total current [14], and a resource that is exhausted by the activity produces cycles between the silent and the active states [15]. Here the feedback is formed by the oscillators themselves, and the result is a memory that remains sensitive. A comparison with previous works is given in the Supporting Information, Section S10.

We first describe the model, with an example of three oscillators. Then we classify the bifurcation of a single oscillator. Thereafter we present the main result, which is the stabilization by the reservoir. The network behaves as a composite entity, the oscillator hydra. Then we obtain the sensitivity of the network. Finally we apply these properties to a memory of frequency that is rewritten by a weak input.

# 2. Oscillators coupled by a reservoir

We present the equations of the network and we show how it evolves in a simple case.

Then we reduce the equations to the amplitudes of the oscillators.

## 2.1. Model and example

Let us consider $N$ oscillators with natural frequencies $\omega_i$, in contact with the same reservoir (Figure 1a). Each oscillator is formed by a capacitor, a negative resistance and a slow branch that behaves as an inductor [1,11]. The voltage $v_i$ and the current of the slow branch $x_i$ follow the equations

$$\frac{dv_i}{dt} = (1 + \mu - S)v_i + bv_i^3 - cv_i^5 - x_i + F\cos(\Omega t) \tag{1}$$

$$\frac{dx_i}{dt} = (1 + \omega_i^2)v_i - x_i \tag{2}$$

All the quantities are dimensionless, and the time is measured in units of the relaxation time of the slow branch. The activity $\mu$ is the excess of the negative resistance over the losses. The coefficient $b$ describes the change of the negative resistance with the voltage, and $c$ is the saturation. The last term is an input of strength $F$ and frequency $\Omega$, which is applied to all the oscillators. The derivation from the circuit is given in the Supporting Information, Section S1.

The state of the reservoir is $S$. It reduces the effect of the negative resistance of all the oscillators in Eq. 1. The reservoir responds to the intensity of the oscillations, which is the sum of the squared voltages, as

$$T\frac{dS}{dt} = K\sum_{j=1}^{N} v_j^2 - S \tag{3}$$

where $T$ is the response time of the reservoir and $K$ is the strength of the response. The reservoir is the only connection between the oscillators. We use $\mu = 0.1$, $b = c = 1$ and $T = 30$.

Figure 1b shows an example of three oscillators with $K = 0.5$ and natural frequencies 2.0, 2.6 and 3.4. The initial voltages are 0.1, 0.05 and 0.025, the initial currents are zero, and the reservoir is at rest, $S = 0$. There is no input at the beginning, and all the oscillators grow by themselves. The first one grows faster because it starts with a larger voltage. The reservoir accumulates this response, and when $S$ becomes larger than $\mu$ the losses dominate for a small oscillation. Hence oscillators 2 and 3 decay, while oscillator 1 remains active and maintains $S = 0.24$ (Figure 1c).

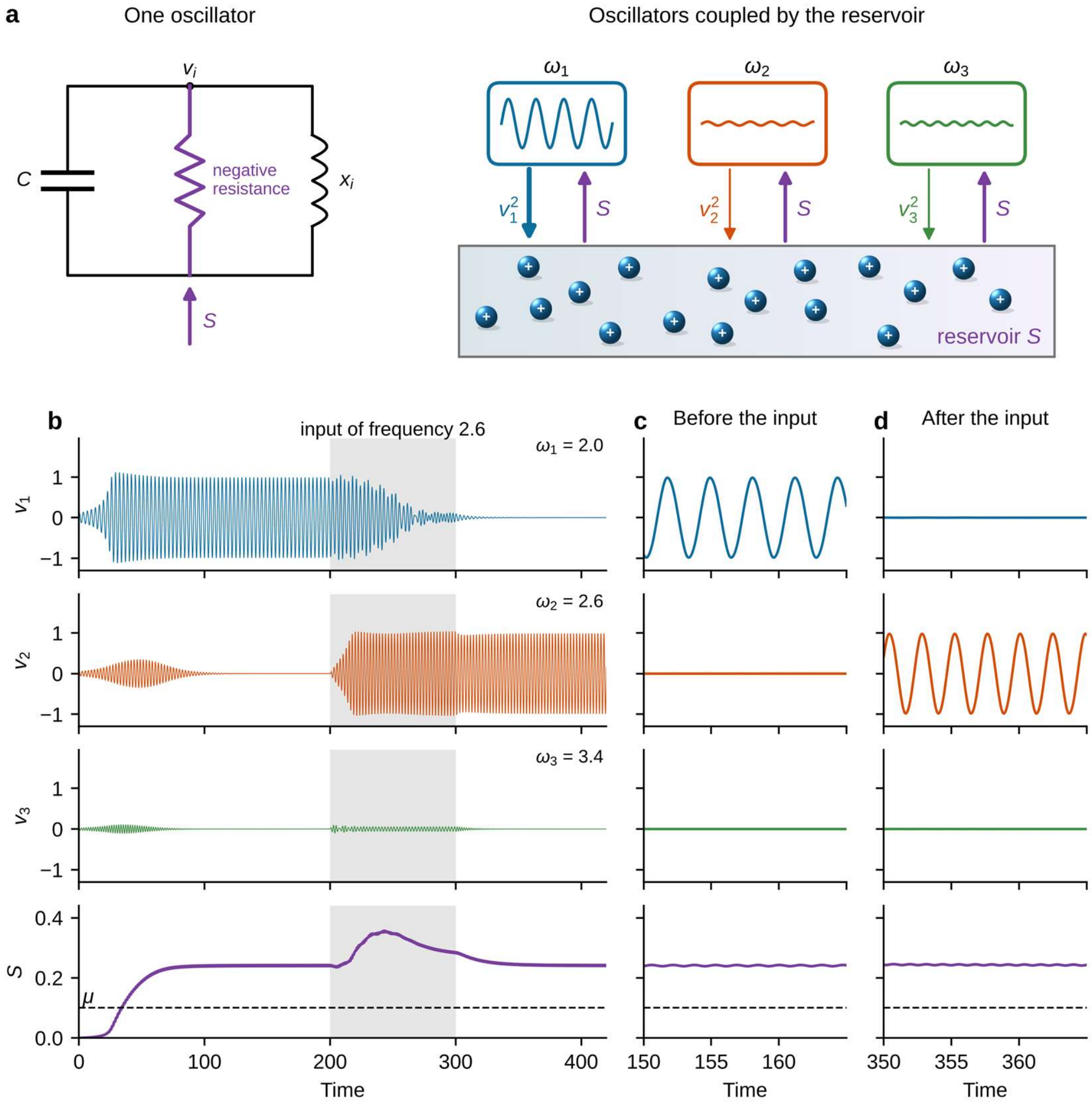

**Figure 1.** Oscillators coupled by a reservoir. (a) Scheme of one oscillator, with a capacitor, a negative resistance and a slow branch, and of the network. Each oscillator changes the reservoir in proportion to the square of its voltage, and the state $S$ of the reservoir reduces the effect of all the negative resistances. (b) Voltages of three oscillators and state of the reservoir. Between times 200 and 300 (shaded) an input of strength $F = 0.1$ and frequency 2.6 is applied. The dashed line is the activity $\mu$. (c) Detail before the input. (d) Detail after the input. $K = 0.5$ and $T = 30$.

At time 200 we apply to the three oscillators an input with the frequency of oscillator 2. This oscillator grows, $S$ increases up to 0.36, and oscillator 1 decays. When the input is removed oscillator 2 remains active and $S$ returns to 0.24 (Figure 1d). The network has replaced the frequency that it remembers. The state of the reservoir is the same for the two memories, since it contains the intensity of the active oscillator and not its frequency.

## 2.2. Shape of the oscillations

The description of the network is simplified if the oscillations are sinusoidal, since each oscillator is then represented by its amplitude. We first show that this condition is satisfied. In Eq. 1 the activity $\mu$ and the state $S$ appear together, and the shape of the oscillation depends on the difference

$$m = \mu - S \tag{4}$$

which is the distance to the threshold of oscillation. Figure 2 compares three cases. An isolated oscillator has $S = 0$ and $m = \mu$. For the small activity $\mu = 0.1$ of this work the limit cycle is close to an ellipse, and the voltage is nearly sinusoidal (Figures 2a and 2d). The harmonics are 4% of the fundamental component. For a large activity, $\mu = 3$, the voltage changes slowly during most of the cycle and then it jumps suddenly (Figures 2b and 2e). This is a relaxation oscillation, and it cannot be represented only by its amplitude.

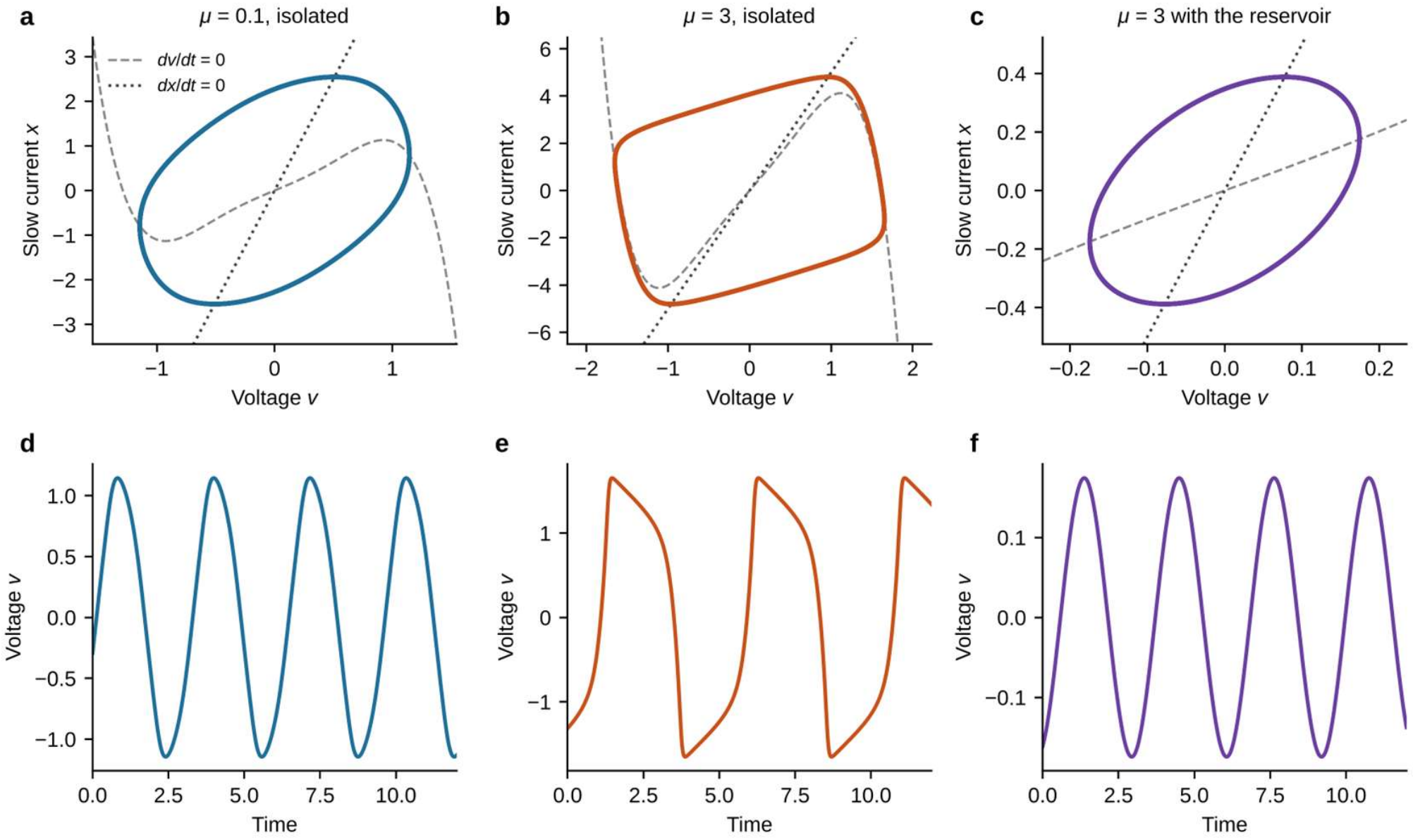

**Figure 2.** Shape of the oscillation, for a natural frequency 2.0. (a-c) Limit cycles in the plane of the voltage $v$ and the slow current $x$. The grey lines are the nullclines, where $dv/dt = 0$ and $dx/dt = 0$ (Supporting Information, Section S2). (d-f) Voltage as a function of time. (a,d) Isolated oscillator with $\mu = 0.1$. (b,e) Isolated oscillator with $\mu = 3$. (c,f) Oscillator with $\mu = 3$ and the reservoir, for $K = 200$ and $T = 30$. The nullcline in (c) is calculated with the average value of $S$.

In the third case the oscillator of $\mu = 3$ is connected to a strong reservoir, with $K = 200$. The state $S$ increases until it compensates the activity. We obtain $S = 3.03$, and only $m = -0.03$ remains. The voltage does not jump any more, and the oscillation becomes sinusoidal, with harmonics of 0.3% (Figures 2c and 2f). Therefore a strong reservoir maintains the oscillations sinusoidal, even if the devices are initially far from the threshold.

## 2.3. Equations of the amplitudes

In the following we use $\mu = 0.1$, and we describe each oscillator by the square of its amplitude,

$$q_i = A_i^2 \tag{5}$$

Averaging Eqs. 1 to 3 over a cycle, without input and neglecting the small ripple of $S$, we obtain

$$\frac{dq_i}{dt} = (m + aq_i - dq_i^2)q_i \tag{6}$$

$$T\frac{dS}{dt} = \frac{K}{2}\sum_{j=1}^{N} q_j - S \tag{7}$$

with the coefficients

$$a = \frac{3b}{4} \tag{8}$$

$$d = \frac{5c}{8} \tag{9}$$

Figures 3a and 3c show the same simulation as Figure 1 in terms of the squared amplitudes. They are obtained from the voltages of the full model as twice the average of $v_i^2$ over a cycle. The averaged equations agree with these values, before and after the input. The first oscillator reaches a large amplitude, and it is replaced by the second one during the input.

Figures 3b and 3d show the simulation for $K = 10$, with the same initial voltages. The behaviour is different. The squared amplitude $q$ is 40 times smaller, and $S$ oscillates slowly around its final value, which is just above $\mu$. Since the reservoir responds with a delay, $S$ first exceeds its final value and the oscillation decreases. Then $S$ falls below $\mu$ and the oscillation recovers. The reservoir corrects the active oscillator in this way until it finds the equilibrium. In Section 4 we will explain these slow oscillations, and why $S$ stops above $\mu$. We will see that this is a new type of state. In addition, the active oscillator is replaced by an input 10 times weaker, which is applied for a longer time.

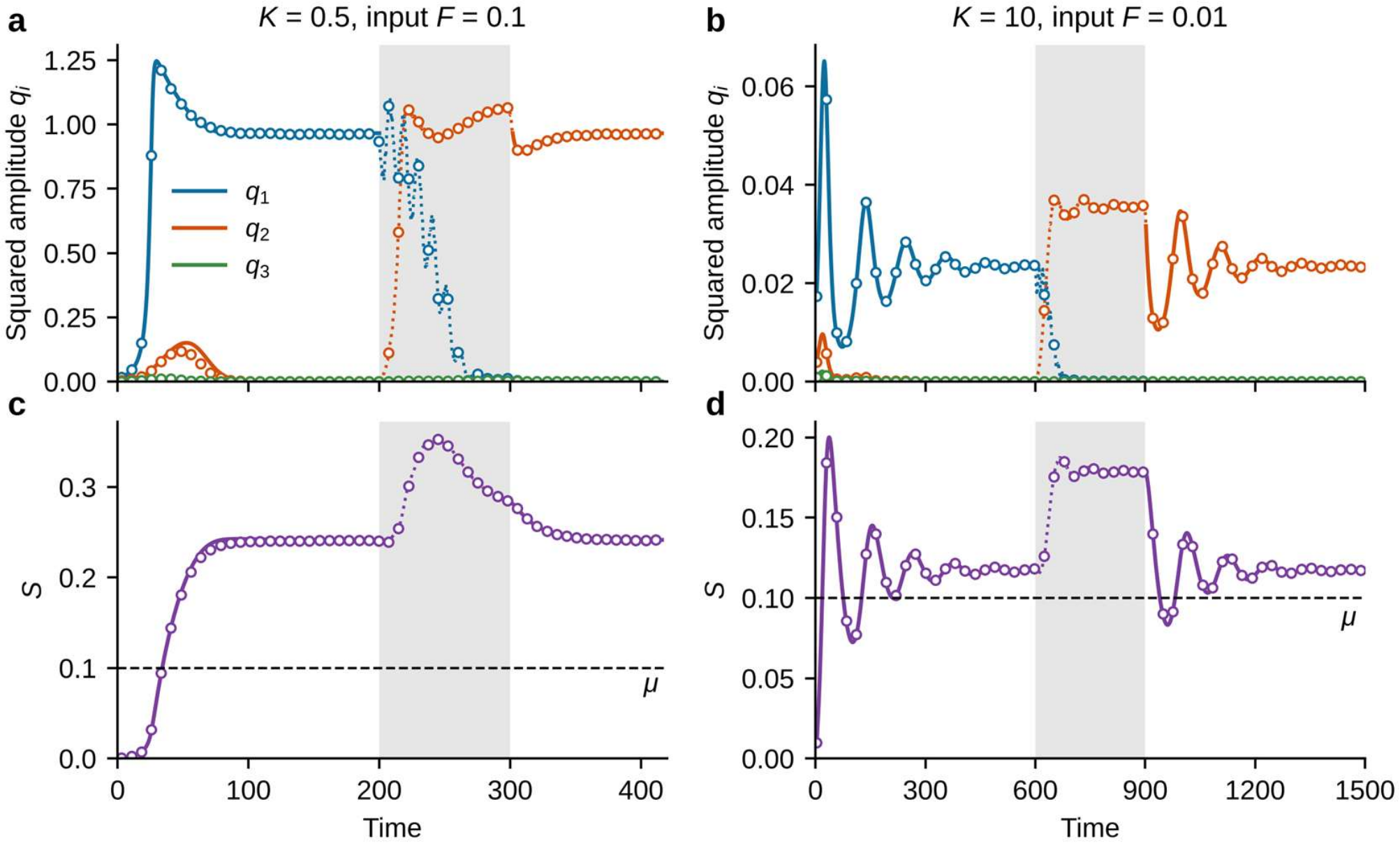

**Figure 3.** Competition of three oscillators. (a,c) Squared amplitudes and state of the reservoir in the simulation of Figure 1, with $K = 0.5$. (b,d) The same for $K = 10$ and a weaker input. The input has the frequency of oscillator 2, and it is applied in the shaded intervals. The symbols are the full model, Eqs. 1 to 3, joined by dotted lines during the input. The solid lines are the averaged equations without input, Eqs. 6 and 7.

## 3. The bifurcation of a single oscillator

In order to understand the states of the network, we consider first one oscillator with a constant value of $m$. By Eq. 6 the stationary oscillation satisfies

$$m = -aq + dq^2 \tag{10}$$

At $m = 0$ the silent state loses its stability in a Hopf bifurcation. The type of bifurcation is given by the sign of the first Lyapunov coefficient [16], which can be calculated from the static current-voltage curve [17]. In our model it is $l_1 = 3b/8$ (Supporting Information, Section S3), so that the type is determined by the sign of $b$.

If $b < 0$ the bifurcation is supercritical (Figure 4a). The oscillation appears with zero amplitude at the threshold and it grows gradually. For each $m$ there is only one stable state, either silent or active.

If $b > 0$ the bifurcation is subcritical (Figure 4b). At the threshold the oscillator jumps to a large amplitude. When $m$ decreases, the oscillation continues until the point

$$m_f = -\frac{a^2}{4d} = -\frac{9b^2}{40c} \tag{11}$$

Between $m_f$ and zero the oscillator can be either silent or active. The two states are separated by the dashed line, which is an unstable oscillation. It works as a barrier.

The barrier is easily understood with a ball in a landscape (Figure 4c). The silent state and the active state are two valleys, and the unstable oscillation is the top of the hill between them. The ball can be in equilibrium at the top, but any small change makes it fall. An oscillation of larger amplitude grows to the upper branch, and one of smaller amplitude disappears.

The limit $m_f$ explains the change of the active oscillator in Figure 3a. The input makes the second oscillator grow, and the two oscillators together increase $S$. When $S$ is larger than $\mu - m_f = 0.325$ the upper branch does not exist, and the first oscillator decays. The second one is maintained by the input until $S$ decreases.

Figure 4d shows the classification. In our network the memory requires the subcritical region, where the two states coexist. In the subcritical case an active oscillator can be maintained with $m < 0$. Then $S$ is larger than $\mu$, and the other oscillators remain silent.

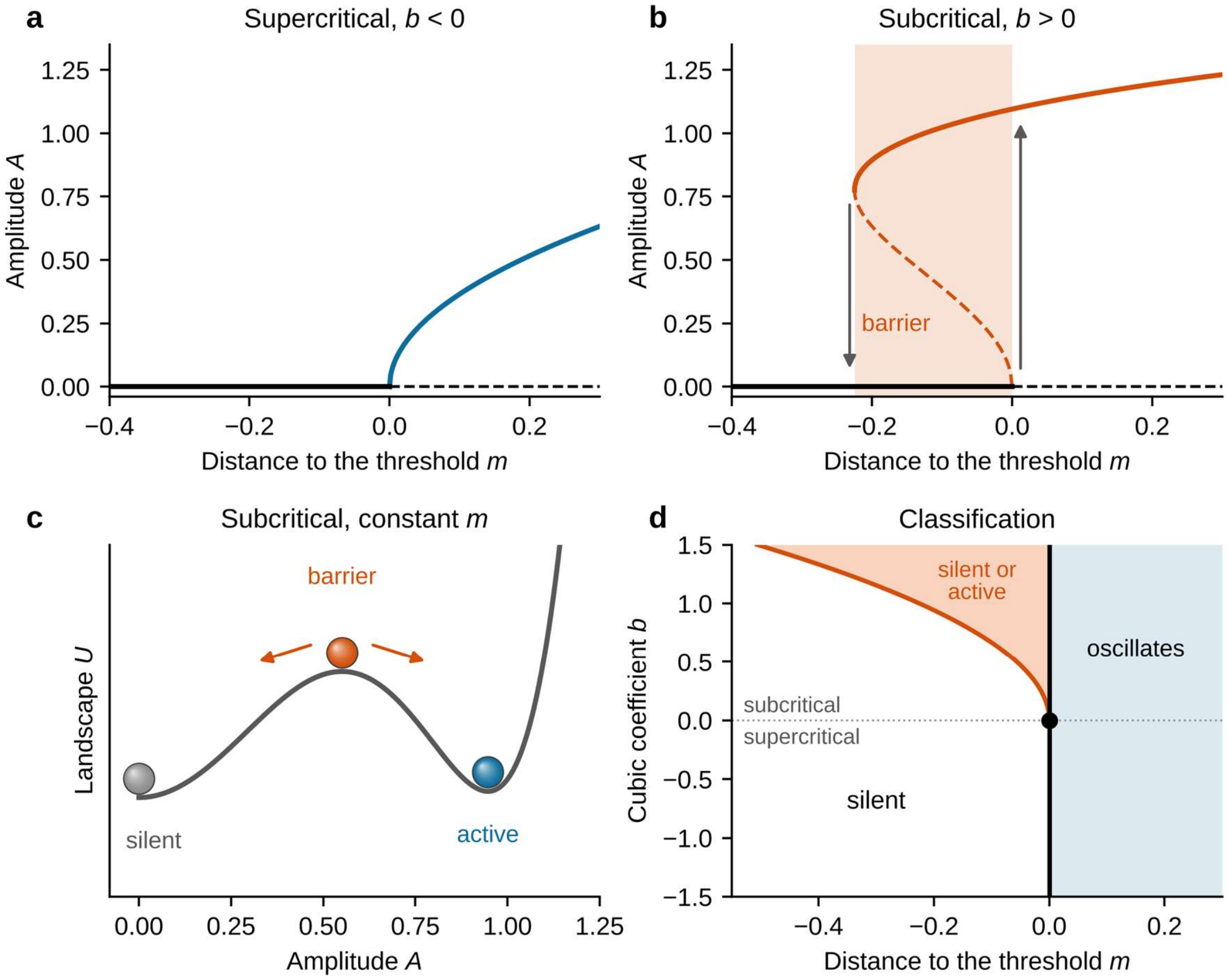

**Figure 4.** Bifurcation of a single oscillator. (a) Amplitude as a function of the distance to the threshold for the supercritical case, $b = -1$ and $c = 0$. (b) Subcritical case, $b = c = 1$. Solid lines are stable and dashed lines are unstable. The arrows are the jumps. (c) Landscape $U$ of the subcritical case for $m = -0.17$. It is defined by $dA/dt = -dU/dA$, using Eq. 6, so that the amplitude moves downhill. (d) Classification as a function of $m$ and $b$, for $c = 1$. The orange line is Eq. 11. In the orange region the silent and the active states are both stable.

In the supercritical case the oscillation exists only for $m > 0$, so that the active oscillator maintains $S$ below $\mu$. But all the oscillators have the same $m$, and therefore the silent ones also grow. Finally all of them oscillate with the same amplitude. When an input is removed the network returns to this common state, and the frequency is not remembered. In the following we consider $b > 0$. A current-voltage curve that is not symmetric contributes a quadratic term, which also favours the subcritical bifurcation (Eq. S18).

## 4. The reservoir stabilizes the unstable oscillation

In the previous section $m$ was a fixed parameter. An isolated oscillator cannot remain on the barrier, since any small change takes it to the upper branch or to silence. In the network the parameter that we choose is $K$, and not $m$. The amplitude depends on $m$, as we have seen, but $m$ also depends on the amplitude, since the oscillation changes the reservoir. For each value of $K$ the network finds the stationary values of $q$ and $m$ together. We show first where the network operates, and then why this state is stable.

Let us consider one active oscillator of squared amplitude $q$, while the others are silent. Two conditions must be satisfied in the stationary state. The first one is the condition of the oscillator, Eq. 10, which is the orange curve in Figure 5a. The second one is the condition of the reservoir. By Eq. 7 its state is $S = Kq/2$, and therefore

$$m = \mu - \frac{K}{2} q \tag{12}$$

This equation gives the blue lines in Figure 5a. It means that an oscillation of larger amplitude increases $S$ and moves the oscillator away from the threshold. The network operates at the point where the two curves intersect.

For a small $K$ the intersection is in the upper branch, and the active oscillator is stable by itself. This is the normal memory. When $K$ increases the blue line is displaced to smaller amplitudes, and the intersection moves along the orange curve. It arrives at the end of the upper branch when $K$ takes the value

$$K_f = a + \frac{4d\mu}{a} \tag{13}$$

which is 1.08 for our parameters. For a larger $K$ the intersection is on the barrier.

On the barrier the oscillator is like the ball at the top of the hill. But now the landscape is not fixed, since the reservoir changes it when the ball moves (Figure 5b). If the amplitude of the oscillation increases $S$ also increases, the landscape tilts and the ball returns. If the amplitude decreases $S$ decreases, the landscape tilts to the other side and the ball also returns.

This is similar to holding a vertical stick on the palm of the hand. The stick falls if the hand does not move. But when the stick begins to fall the hand moves to the same side, and the stick remains vertical. Here the ball at the top of the hill is the stick, and the reservoir is the hand.

Figure 5c shows this effect when the amplitude is changed by 10%. If $S$ is constant the oscillator escapes. If the reservoir responds, the oscillator returns to the initial point. The reservoir thus converts the unstable oscillation into a stable state of the network.

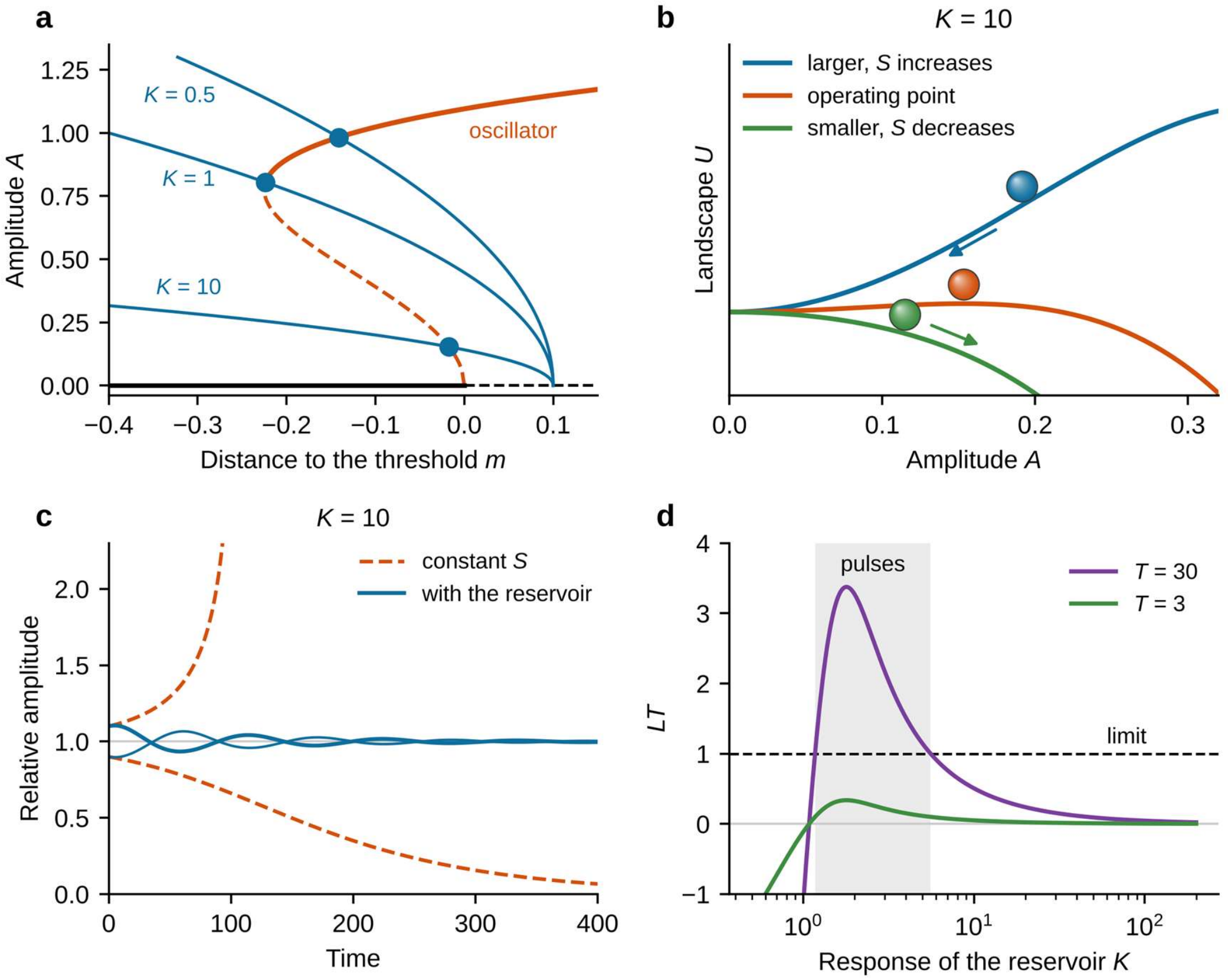

**Figure 5.** Stabilization by the reservoir. (a) The orange curve is the stationary oscillation, Eq. 10, stable in the solid line and unstable in the dashed line. The blue lines are the stationary reservoir, Eq. 12. The points are the states of the network. (b) Landscape $U$ for $K = 10$ at the operating point, and when the amplitude is 25% larger or smaller and the reservoir has responded. (c) Evolution when the amplitude is changed by 10% from the point of $K = 10$, for a constant $S$ and for the reservoir with $T = 30$. The amplitude is relative to that of the point. (d) Condition of stability, Eq. 15. The state is stable if $LT$ is below the dashed line. In the shaded interval the reservoir with $T = 30$ is too slow and the amplitude pulses.

The hand must move before the stick falls. In the same way, the reservoir must respond before the oscillator escapes. The rate of escape for a constant $S$ is

$$L = q(a - 2dq) \tag{14}$$

and the time of response of the reservoir is $T$. The analysis of Eqs. 6 and 7 gives the condition of stability (Supporting Information, Section S4)

$$LT < 1 \tag{15}$$

This is the condition for the active oscillator and the reservoir in the averaged model. The silent oscillators must also satisfy $S > \mu$. The effect of the periodic ripple of the reservoir in the full model is examined in the Supporting Information, Section S5.

For $T = 30$ the reservoir is too slow when $K$ is between 1.2 and 5.6, and the amplitude pulses (Figure 5d). For a larger $K$ the state is stable, because the escape is slow close to the threshold. For $T = 3$ the amplitude does not pulse for any $K$.

Now we can explain the slow oscillations of $q$ and $S$ in Figures 3b and 3d. Since the reservoir responds with a delay, the ball passes the top of the hill several times before it stops, as the hand that moves to both sides until the stick is vertical. For $K = 10$ the linear analysis gives a period of 110 (Supporting Information, Section S4), which is the separation of the maxima of $S$ in Figure 3d. It is the amplitude that changes with this period, while the voltage oscillates with a period of about 3.

The equilibrium is found at $S = 0.117$, slightly above $\mu = 0.1$. At this point the losses dominate for a small oscillation, and the silent oscillators cannot start. The active oscillator has the same losses, but the nonlinear terms of Eq. 1, mainly the cubic one, give it an additional gain, because its amplitude is not zero. This gain compensates exactly the difference between $S$ and $\mu$. If $S$ were equal to $\mu$ the amplitude of the active oscillator would grow, and it would increase $S$ again. The active oscillator thus maintains the reservoir just above the threshold, and in this way it keeps the others silent but close to it.

In addition only one oscillator can be on the barrier. If there were two of them, the one of larger amplitude would grow at the expense of the other. The reservoir would not correct this change, since it only responds to the total intensity (Supporting Information, Section S4).

This is an important difference with a weak reservoir. For $K = 0.5$ two oscillators that start with the same voltage remain active together, both with the amplitude 0.80. For $K > K_f$ a stationary state with several active oscillators is unstable in the averaged model (Supporting Information, Section S4). The stable state of the network, when it exists, stores a single frequency.

These results show that the oscillators are not independent elements that are later connected. The active one needs the reservoir to remain on the barrier, and the others are silent only because the active one maintains $S$ above $\mu$. None of them has this state when it is isolated. The network is a composite entity, similar to a hydra, the animal that has a single body and many arms. We therefore call it the oscillator hydra.

Figure 6 shows the operation of the hydra in the case of a reservoir of ions. The total number of ions is constant. Ions enter and leave the arm in each cycle of the voltage. We assume that the arm is nearly full, so that it loses more ions in one half of the cycle than it gains in the other. An active arm thus gives ions to the body, and it recovers them when it becomes silent. The state $S$ represents the change of the activity of the oscillators that is caused by the ions transferred to the common reservoir (Supporting Information, Section S1). We assume that these ions increase the inhibition of the oscillators.

At the beginning the arms are silent (Figure 6a). All of them start to oscillate and give ions to the body (Figure 6b). $S$ increases above $\mu$, the oscillations decay, and only one arm remains active (Figure 6c). Then a weak signal arrives from outside and touches the hydra, so that it acts on all the arms (Figure 6d). Only the arm that has the frequency of the signal responds by resonance. When it grows it also gives ions to the body, and the previous arm loses its activity (Figure 6e). When the signal ends the new arm remains active (Figure 6f). The hydra remembers the signal.

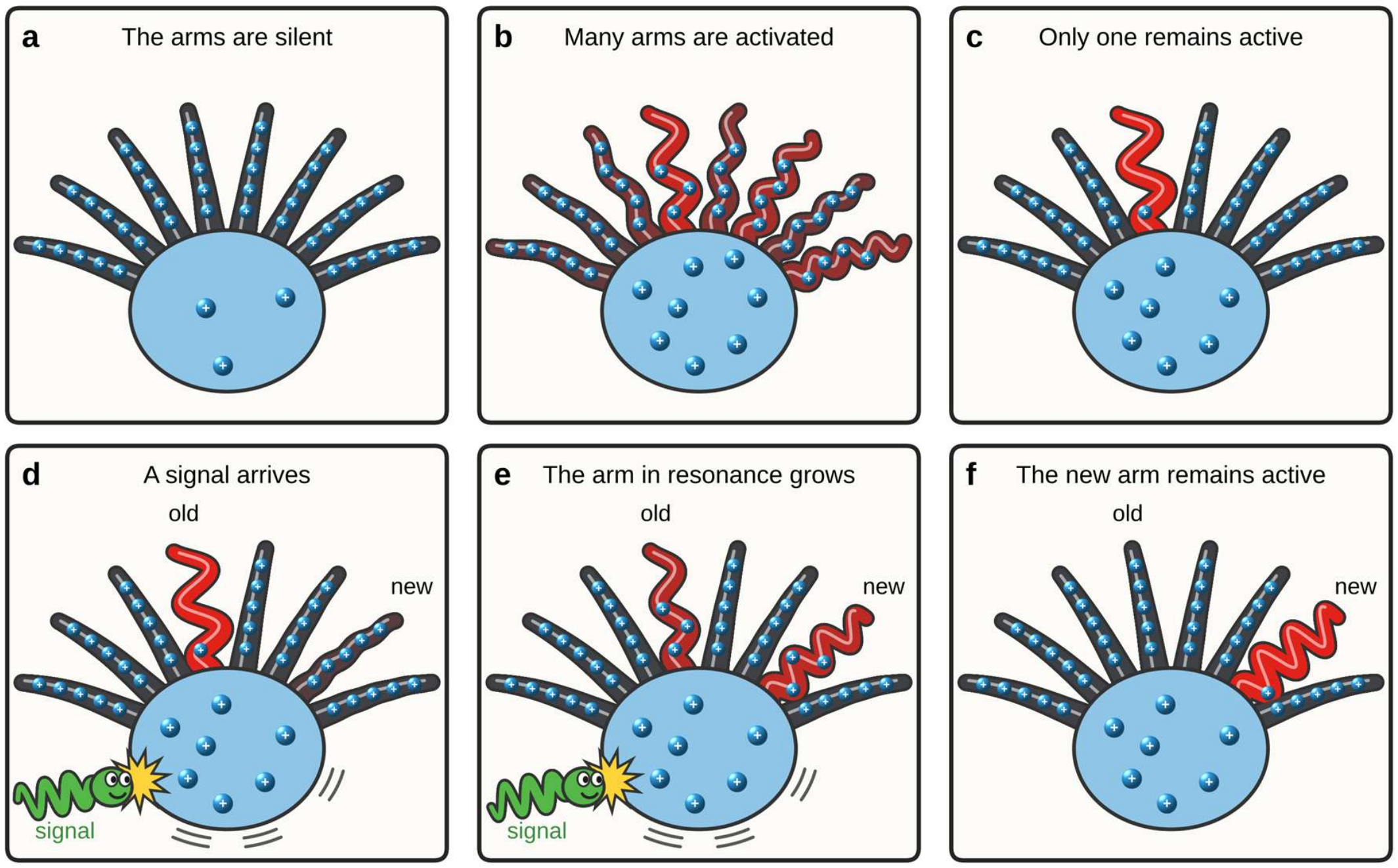

**Figure 6.** The oscillator hydra. The body is the reservoir and each arm is an oscillator. Silent arms are black and active arms are red, and the waves of the arms represent the amplitude. The blue spheres are ions, and their total number is the same in all the pictures. (a-c) Selection of one active arm, at times 5, 115 and 1000. (d-f) Change of the active arm by a signal of strength 0.002 with the frequency of the new arm, which is applied between times 1500 and 2500. The signal is represented by the green animal, and its tail has the waves of the new arm. The times are 1515, 1685 and 2905. The amplitudes are obtained from the simulation of 8 oscillators with $K = 10$ and $T = 30$. The number of spheres is an illustration of the transfer of ions, which is calculated from the simulated amplitudes (Supporting Information, Section S11).

We also studied what happens if the active oscillator is removed, in a network of 32 oscillators with a weak noise. The stored frequency is lost, but another oscillator takes its place with the same amplitude. The network recovers the state with a single active oscillator in the 100 cases that were simulated (Supporting Information, Section S11). This property is similar to that of the hydra of mythology, which grew new heads when one of them was cut.

# 5. The memory remains sensitive to a weak input

A memory must maintain a state, but it must also be able to change when a new signal arrives. In a network of oscillators these two requirements are normally opposed. The active oscillator maintains the others silent and far from the threshold, so that they do not respond to a weak signal. The memory is robust, but the network is insensitive, and only a strong input is able to change the stored frequency.

The state on the barrier mitigates this conflict. We show here that the active oscillator maintains the memory and, at the same time, it prepares the silent oscillators to respond to a weak input. The explanation has three steps. We first find the position of the silent oscillators in the bifurcation diagram, then we calculate their response to an input, and finally we compare this response with the amplitude of the active oscillator.

## 5.1. Position of the silent oscillators

All the oscillators are in contact with the same reservoir, so that they have the same $S$ and the same $m$. In the bifurcation diagram they are always on the same vertical line, and they differ only in the amplitude. Figure 7a shows the three oscillators of Figure 1 without the input. At the beginning $m$ is positive and all of them grow. The first one arrives at the upper branch. When $m$ becomes negative the barrier appears. Finally oscillator 1 is above the barrier and oscillators 2 and 3 are below it, so that they fall to zero amplitude. The silent oscillators are therefore on the horizontal axis, just below the active one.

Let us now increase $K$. The reservoir responds more strongly to the same oscillation, and a smaller amplitude of the active oscillator is sufficient to maintain the state $S$. Each value of $K$ gives one point for the active oscillator in Figure 7b. When $K$ increases this point follows the dashed line, which is the barrier, towards smaller amplitudes. The line ends at zero amplitude and $m = 0$, which is the Hopf bifurcation. Since $m$ is common, the silent oscillators also approach the threshold. They remain silent, because $S$ is still larger than $\mu$, but they are almost ready to oscillate.

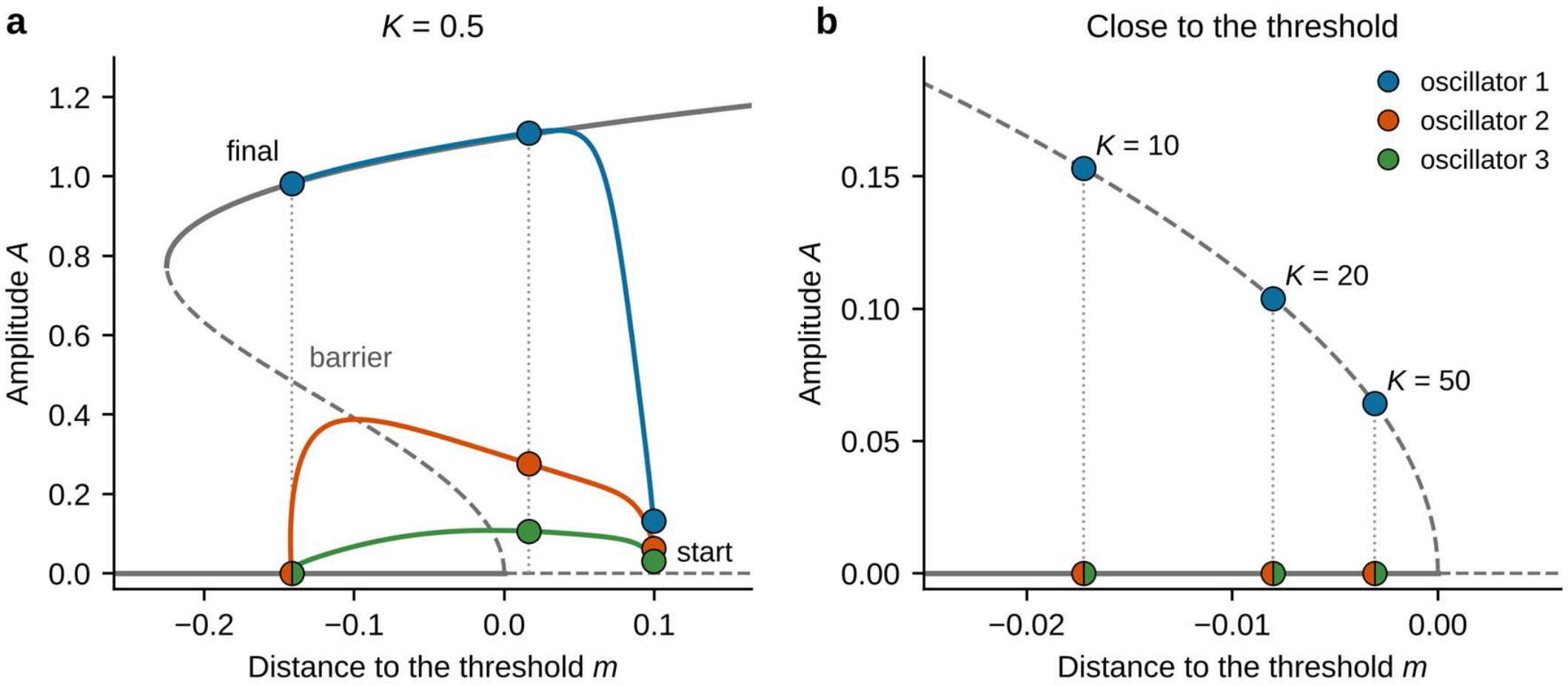

**Figure 7.** Active and silent oscillators on the bifurcation diagram, with Eqs. 6 and 7. (a) Evolution of the three oscillators of Figure 1 for $K = 0.5$. The dotted lines join the oscillators at the same time, 3, 32 and 400 from right to left, in the absence of an input. (b) Final states for three values of $K$. The active oscillator is on the barrier, and the symbol of two colours represents oscillators 2 and 3, which are silent. The grey lines are the stationary oscillation, Eq. 10, stable in the solid line and unstable in the dashed line.

### 5.2. Response to a weak input

The response of a silent oscillator depends on how far it is from the threshold. We define this distance as

$$g = S - \mu \tag{16}$$

The losses of a silent oscillator exceed the negative resistance by the quantity $g$. When it receives a weak input of strength $F$ and of its own frequency, it reaches an amplitude $A_s$ that is obtained from Eqs. 1 and 2 without the nonlinear terms and with a constant $S$,

$$A_s = \frac{F}{g} \tag{17}$$

The same input thus produces an oscillation of larger amplitude when the distance to the threshold is smaller. We define the gain as the ratio of the amplitude to the input,

$$\chi = \frac{A_s}{F} = \frac{1}{g} \tag{18}$$

For large $K$ the intersection of Eqs. 10 and 12 is close to $m = 0$, and we obtain the amplitude of the active oscillator and the gain of the silent ones as

$$A^2 \approx \frac{2\mu}{K} \tag{19}$$

$$\chi = \frac{1}{g} \approx \frac{K}{2a\mu} \tag{20}$$

The gain increases in proportion to $K$, while the amplitude of the active oscillator decreases as $K^{-1/2}$. The product of the two results is

$$\chi A^2 \approx \frac{1}{a} \tag{21}$$

which does not depend on $K$. The sensitivity is therefore obtained at the expense of the intensity of the memory.

Figure 8 compares these results with the full model. When $K$ increases from 0.5 to 1 the network moves away from the threshold, and the gain decreases from 7 to 4.5. This is the normal behaviour of a competition. On the barrier the tendency is the opposite. The gain is 57 for $K = 10$ and 303 for $K = 50$, while one oscillator remains active in all the cases.

The approach to the threshold has a limit, because $S$ contains a small ripple at twice the frequency of the active oscillator. When $g$ is very small the ripple excites the oscillators of similar frequency. For an active oscillator of frequency 2.0 and the silent frequencies of Figure S1b, the silent oscillators are stable up to $K = 500$ for $T = 30$, and they are unstable for $K = 1000$. The limit depends on the response time of the reservoir and on the distribution of frequencies (Supporting Information, Section S5).

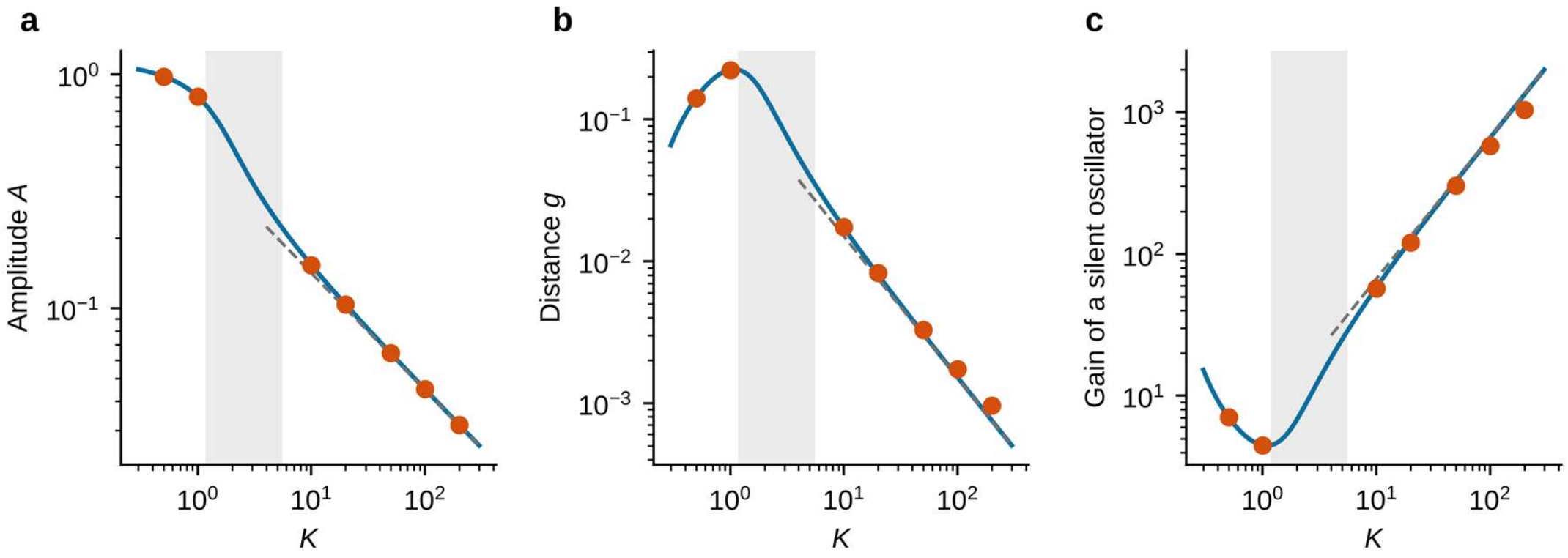

**Figure 8.** Approach to the threshold when the response of the reservoir increases. (a) Amplitude of the active oscillator. (b) Distance of the silent oscillators to the threshold. (c) Gain of a silent oscillator at its natural frequency. The solid lines are obtained from Eqs. 10 and 12, the dashed lines are Eqs. 19 and 20, and the symbols are the full model, with frequencies 2.0 for the active oscillator and 2.6 for the silent one. The shaded interval is that of Figure 5d.

### 5.3. Meaning of the sensitivity

We can now see why the sensitivity is important. In order to change the memory, the oscillator that receives the input must grow until it competes with the active one for the reservoir. Let us consider an input of strength 0.002. For $K = 0.5$ the silent oscillator reaches an amplitude of 0.014, while the active one has 0.98. The input is not noticed by the network. For $K = 10$ the same input produces, according to Eq. 17, an amplitude of 0.11, which is comparable to 0.15 of the active oscillator. Now the new oscillator is able to take the control of the reservoir.

Two effects contribute to this result. The silent oscillators respond more, and the active one has a smaller amplitude and is easier to replace. A weak signal is thus sufficient to change the memory. In addition, it excites mainly the oscillator of its own frequency, and this oscillator remains active when the signal disappears. The network detects a weak and transient signal, selects the oscillator of its frequency and stores the result. These functions normally require an amplifier, a filter and a separate memory.

## 6. Application to a memory of frequency

We demonstrate the operation of the network as a memory. We calculate first the replacement of the stored frequency by a weak input, and then the effect of the noise. Finally we apply a signal that changes with time.

### 6.1. Replacement of the stored frequency

We consider a network of 32 oscillators, with natural frequencies distributed between 1.5 and 4.5 in a geometric series. The memory is then one of these 32 frequencies. The oscillator of frequency 1.99 is active and represents the stored frequency. Then we apply the weak input of strength 0.002, with frequency 2.64, during a time of 1000.

For $K = 0.5$ the input has no effect (Figure 9a). For $K = 10$ the oscillator of frequency 2.64 grows, it takes the control of the reservoir, and the previous one decays (Figure 9b). When the input stops the new frequency remains. The network is not reset or disconnected at any moment.

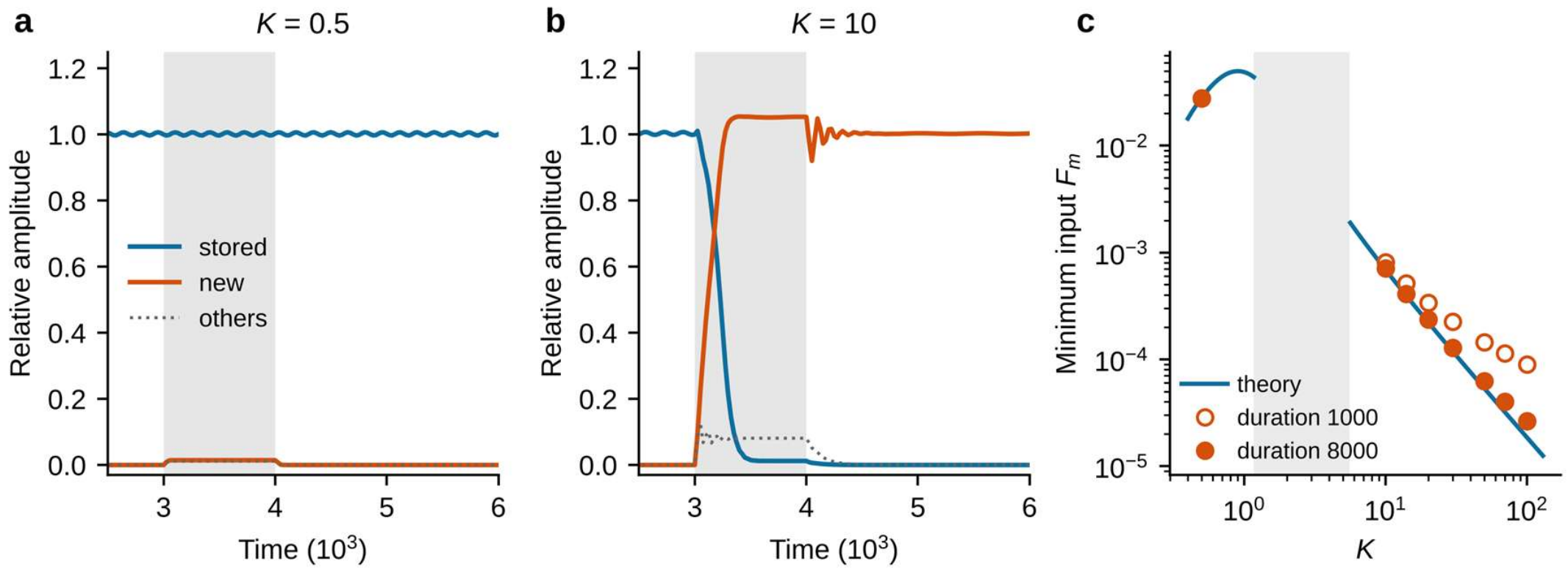

**Figure 9.** Memory of frequency with 32 oscillators. (a,b) Amplitude of the stored oscillator, the oscillator of the new frequency, and the largest of the others, relative to the initial amplitude, which is 0.98 for $K = 0.5$ and 0.15 for $K = 10$. The input of strength 0.002 is applied in the shaded interval. (c) Minimum input that replaces the stored frequency in a system of two oscillators, for two durations of the input. The line is the theory for a long input (Supporting Information, Section S6). In the shaded interval the amplitude pulses.

Figure 9c shows the minimum input that is able to replace the memory. This value can be calculated. During the input the two oscillators are active and share the reservoir. When the amplitude of the new one increases, that of the stored one decreases. If the input is weak the two oscillators arrive at an equilibrium, and the stored one recovers when the input ends. But there is a maximum input for which this equilibrium exists. Above it the new oscillator takes the control of the reservoir. For large $K$ we obtain (Supporting Information, Section S6)

$$F_m \approx \frac{2}{3\sqrt{6}} Ag \approx 0.27Ag \tag{22}$$

and by Eqs. 19 and 20 the minimum input depends on the strength of the reservoir as

$$F_m \approx \frac{2a}{3\sqrt{6}} \left(\frac{2\mu}{K}\right)^{3/2} \tag{23}$$

The theory agrees with the simulations for a long input (Figure 9c). The minimum input is 0.028 for $K = 0.5$ and 0.0007 for $K = 10$. On the barrier with $K = 10$ the memory is therefore changed by an input 40 times weaker than in the normal memory. For $K = 50$ it is 0.00006 if the input is long, but 0.00015 if the duration is 1000, since the oscillators respond more slowly when they are closer to the threshold.

The sensitivity has a cost. The time that a silent oscillator needs to respond is $2/g$, which increases from 14 for $K = 0.5$ to 115 for $K = 10$. The oscillators must also be more similar. In our simulations the memory is maintained for a dispersion of the activity of 20% of $\mu$ when $K = 0.5$, of 3% when $K = 10$, and of 1% when $K = 50$. The tolerance to noise also decreases (Supporting Information, Section S9). The value of $K$ is therefore a compromise. For $K = 10$ and a moderate noise the network maintains the memory in all the simulations, and it is still rewritten by an input 35 times weaker than for $K = 0.5$.

### 6.2. Effect of the noise

A weak signal is normally accompanied by noise, and a silent oscillator amplifies both of them. The amplification depends on the distance $g$ to the threshold, which is determined by the reservoir. When $g$ decreases the amplitude produced by the signal increases as $1/g$, Eq. 17. The noise contains many frequencies, and the oscillator responds only to those that are close to its natural frequency, in an interval of width $g$ approximately. This interval becomes narrower when $g$ decreases, and the amplitude produced by the noise increases only as $g^{-1/2}$. Therefore the signal is amplified more than the noise.

For a white noise of intensity $D_n$ added to Eq. 1, the ratio of the power of the signal to that of the noise in the silent oscillator is (Supporting Information, Section S9)

$$\frac{P_s}{P_n} \approx \frac{F^2}{2gD_n} \frac{\omega_i^2}{1+\omega_i^2} \tag{24}$$

This ratio increases when $g$ decreases. The change from $K = 0.5$ to $K = 10$ improves this ratio by a factor of 8. The oscillator needs a longer time to respond, as we have seen.

The noise can also be useful. In stochastic resonance a certain level of noise improves the response to a weak signal [18]. This effect occurs in sensory neurons [19]. We have observed it in a thyristor oscillator close to the bifurcation, with an improvement of 6.8 dB in the signal to noise ratio [11]. In resistive memories the noise reduces the errors of writing [20].

The network shows a similar effect in the memory of frequency. Let us consider an input that is too weak to replace the memory. For $K = 10$ and $F = 0.0007$ the new oscillator grows and the stored one decreases slightly, but the memory recovers when the input stops (Figure 10a). If we add a moderate noise the fluctuations complete the change, and the new frequency remains (Figure 10b). The input selects the oscillator, and the noise helps it to take the control of the reservoir.

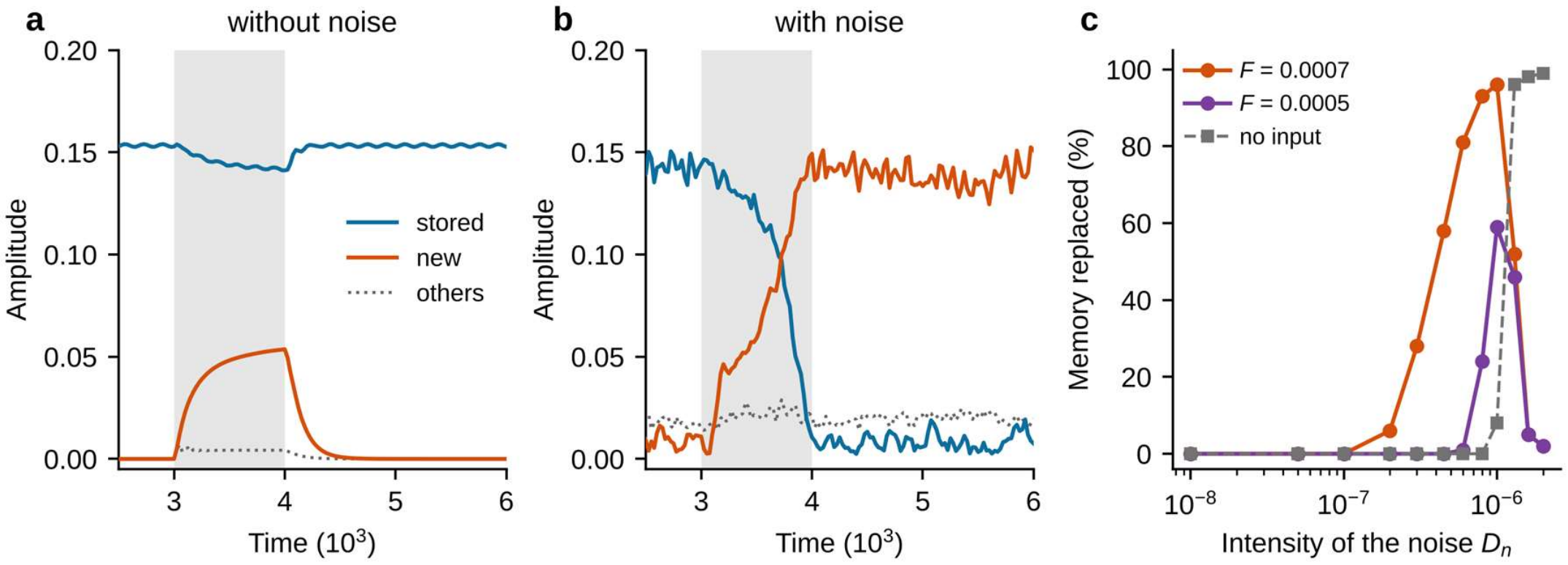

**Figure 10.** Effect of the noise on the memory with 32 oscillators, for $K = 10$. (a) Input of strength 0.0007 and duration 1000 (shaded), without noise. The memory is maintained. (b) The same input with noise of intensity $6 \times 10^{-7}$. The memory is replaced. (c) Percentage of 100 cases in which the oscillator of the input replaces the stored one, as a function of the noise, for two inputs. The dashed line is the percentage of memories that are lost without input. The input is applied at time 3000, and the final state is observed at time 6000.

Figure 10c shows that there is an optimum noise. Without noise the input of strength 0.0007 never replaces the memory. For $D_n = 8 \times 10^{-7}$ the correct frequency is stored in 93% of the cases, while during the same time the memory is always maintained if there is no input. The noise in the band of frequencies of the network is in this case more than twice the signal.

For a noise of the order of $10^{-6}$ and larger, the probability of losing the stored frequency without an input increases over the time of the simulation. It is 8% for $10^{-6}$ and 96% for $1.3 \times 10^{-6}$. The existence of an optimum is consistent with a crossing of the threshold assisted by noise, similar to stochastic resonance. It is a consequence of the operation next to the limit of coexistence of the two oscillators, and the noise becomes a resource to write in the memory a signal that is below the minimum input.

### 6.3. Response to a melody

The network can also follow a signal that changes with time. We apply to the 32

oscillators a melody of six notes, together with a weaker second voice and noise (Figure 11a). Each note is short, with a duration of 100. The oscillators must therefore respond rapidly, and we use the normal regime of competition, $K = 0.5$, with a fast reservoir of $T = 3$.

Consider first independent oscillators that can be either silent or active. They respond to the melody and to the second voice, and they remain active after each note. At the end a large part of the oscillators is active, and the melody is lost (Figure 11b).

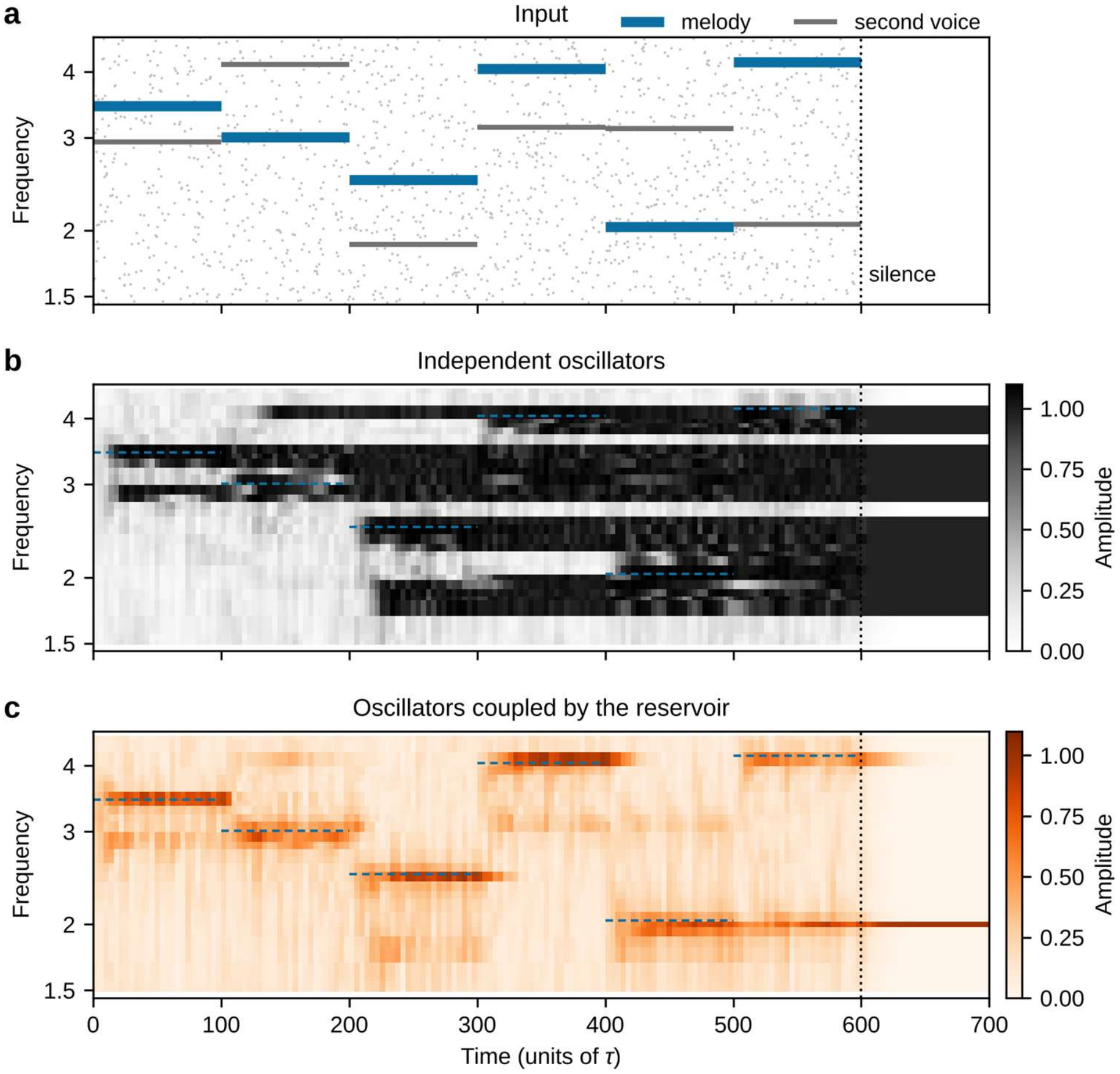

**Figure 11.** Response to a melody. (a) The input, with a melody, a weaker second voice and noise (dots, schematic). (b) Amplitude of 32 independent oscillators, $K = 0$ and $\mu = -0.15$, as a function of time. (c) The same for oscillators coupled by the reservoir, $K = 0.5$, $\mu = 0.1$ and $T = 3$. The dashed lines are the notes of the melody. The input stops at the dotted line.

With the reservoir each new note normally replaces the previous one, and the network follows the melody (Figure 11c). The second voice and the noise produce only a weak response, because the active oscillator maintains the others below the threshold. When the signal stops a single frequency remains. In this example it is that of the fifth note, since the second voice of the last note has the same frequency and helps the oscillator that was already active.

We repeated the calculation for 40 different melodies (Supporting Information, Section S8). The oscillator of largest amplitude corresponds to the melody in 93% of the notes, and in 73% with independent oscillators. The last note is maintained after the signal in 35 of the 40 cases. A bank of passive resonators also identifies 93% of the notes (Supporting Information, Section S8). The distinctive property of the coupled network is not a better identification. The network selects one frequency by itself, and it retains this frequency after the input ends.

## 7. Discussion

The results can be understood by the position of the reservoir with respect to the threshold. With a strong response the reservoir finds its equilibrium slightly above $\mu$. The distance $g = S - \mu$ is positive, so that the silent oscillators do not start and the memory is maintained. But this distance is small, so that a weak input is sufficient to activate one of them. The active oscillator compensates the same distance by its own nonlinearity. This is a collective dynamical state in which the element that stores information simultaneously prepares all the other elements to receive new information.

The coupling by a reservoir has two elements that are absent in the coupling by a resistance. The reservoir adds the intensity of all the oscillations, and it has its own response time. The first element produces the competition between oscillators of different frequencies. The second one determines if the reservoir is able to hold an oscillator on the barrier, and it produces the slow oscillations of the amplitude before the equilibrium. The reservoir is therefore an active part of the dynamics, and not only a connection.

In the models of hearing each oscillator is adjusted to the threshold by its own feedback [8]. In the oscillator hydra one oscillator adjusts all the others, and it stores a frequency at the same time. The memory of frequency and the operation close to a Hopf bifurcation are known separately, and the reservoir combines them in a single state.

The competition is related to that of the modes of a laser, which share the same gain [6]. If the reservoir follows the oscillations without delay, Eqs. 6 and 7 have the form of the equations of two modes that saturate each other (Supporting Information, Section S10). In our network the memory with a strong reservoir is due to the subcritical bifurcation of each oscillator, and the response time of the reservoir decides if it is stable.

Equation 3 is a general law for a medium that accumulates the effect of the oscillations and modifies the negative resistance of the devices. The ions of an electrolyte that is shared by organic electrochemical transistors are a natural candidate. The electrolyte provides a global regulation of the devices [2], and the concentration of ions modifies the excitability of organic artificial neurons [21]. In addition, the capacitance of the channel depends on the voltage, so that an oscillation can displace ions in one direction. This displacement does not depend on the sign of the voltage and it increases with the square of the amplitude, as required in Eq. 3 (Supporting Information, Section S1). The sign, the magnitude and the response time of this effect must be determined for each material.

The main application of the network is the detection of weak signals that are not permanent. The frequency of the signal remains stored, and it can be read later. An example is a sensor of vibrations, which indicates that a machine has produced an anomalous frequency. For $K = 10$ a silent oscillator responds in about 50 cycles, and the input of Figure 9b contains 420 cycles. This is 0.4 s at a frequency of 1 kHz.

A second application is the recording of biological rhythms. Organic electrochemical transistors measure the activity of the brain in direct contact with the tissue [22]. A network of these devices could detect a weak rhythm and remember it. At a frequency of 10 Hz the same number of cycles corresponds to 42 s, and the method is suitable for rhythms that are maintained during this time. A faster response is obtained with a smaller $K$ or a stronger input.

The network is also an element for physical computing [1]. It selects one input among several and maintains the result, without direct connections between the oscillators. In the network of 32 oscillators the state has 32 possible values, and it is changed without erasing the previous one. The memory is maintained while the oscillators are supplied with energy.

## 8. Conclusions

We have shown that the oscillator hydra, a network of oscillators coupled by a common reservoir, remembers one frequency and is very sensitive to the others. The stored frequency can be replaced by a weak input, and it is not necessary to erase the memory before. This property is obtained when the bifurcation is subcritical and the response of the reservoir is strong. The reservoir then holds the active oscillator in a state that is unstable for an isolated device, and the silent oscillators are placed next to the threshold. This collective state does not exist in the separate oscillators. When the active oscillator is removed in the simulations, another one takes its place, and the network recovers the state with a single active oscillator.

For strong feedback, within the range of stability, the resonant gain increases in proportion to $K$, and the minimum amplitude of a long resonant input decreases as $K^{-3/2}$. A moderate noise permits to store a signal that is below the minimum. The price is a slower response and a lower tolerance to dispersion and strong noise. The oscillators need no direct connection, which suggests to realize the network with several electrochemical transistors that share the same ions. The network can be applied to sensors that detect a weak signal and remember its frequency.

## Data Availability Statement

The data presented here can be accessed at https://doi.org/10.5281/zenodo.25787737 (Zenodo) under the license CC-BY 4.0 (Creative Commons Attribution 4.0 International).

## Acknowledgments

This work was funded by the European Research Council (ERC) via Horizon Europe Advanced Grant, grant agreement nº 101097688 ("PeroSpiker").

## AI Use Statement

ChatGPT (OpenAI) and Claude (Anthropic) were used as assistance tools in the preparation of this work, including the analysis, simulations, figures and writing. The author directed the work, checked the results and takes full responsibility for the content.

## References

[1] G. Rivera-Sierra, J. Bisquert, R. Fenollosa, Self-oscillatory neuron-like devices for unconventional computing applications, Chem. Rev. 126, 5792–5851 (2026).

[2] P. Gkoupidenis, D. A. Koutsouras, G. G. Malliaras, Neuromorphic device architectures with global connectivity through electrolyte gating, Nat. Commun. 8, 15448 (2017).

[3] D. J. Schwab, A. Baetica, P. Mehta, Dynamical quorum-sensing in oscillators coupled through an external medium, Physica D 241, 1782–1788 (2012).

[4] W. A. Edson, Frequency memory in multi-mode oscillators, IRE Trans. Circuit Theory 2, 58–66 (1955).

[5] H. M. Aumann, Multimode and multistate ladder oscillator and frequency recognition device, US Patent 3,967,210 (1976).

[6] W. E. Lamb, Theory of an optical maser, Phys. Rev. 134, A1429–A1450 (1964).

[7] T. Pérez, A. Scirè, G. Van der Sande, P. Colet, C. R. Mirasso, Bistability and all-optical switching in semiconductor ring lasers, Opt. Express 15, 12941–12948 (2007).

[8] S. Camalet, T. Duke, F. Jülicher, J. Prost, Auditory sensitivity provided by self-tuned critical oscillations of hair cells, Proc. Natl. Acad. Sci. U.S.A. 97, 3183–3188 (2000).

[9] V. M. Eguíluz, M. Ospeck, Y. Choe, A. J. Hudspeth, M. O. Magnasco, Essential nonlinearities in hearing, Phys. Rev. Lett. 84, 5232–5235 (2000).

[10] F. Gomez, T. Lorimer, R. Stoop, Signal-coupled subthreshold Hopf-type systems show a sharpened collective response, Phys. Rev. Lett. 116, 108101 (2016).

[11] S. E. T. Ng, N. Mathews, R. Fenollosa, J. Rubio-Magnieto, J. Bisquert, Capacitive tuning of thyristor oscillators enables neuron-like signal amplification, Phys. Rev. Appl. 25, 024010 (2026).

[12] K. Pyragas, V. Pyragas, H. Benner, Delayed feedback control of dynamical systems at a subcritical Hopf bifurcation, Phys. Rev. E 70, 056222 (2004).

[13] A. A. Golovin, A. A. Nepomnyashchy, Feedback control of subcritical oscillatory instabilities, Phys. Rev. E 73, 046212 (2006).

[14] M. Salman, C. Bick, K. Krischer, Bifurcations of clusters and collective oscillations in networks of bistable units, Chaos 31, 113140 (2021).

[15] S. di Santo, R. Burioni, A. Vezzani, M. A. Muñoz, Self-organized bistability associated with first-order phase transitions, Phys. Rev. Lett. 116, 240601 (2016).

[16] J. Guckenheimer, P. Holmes, Nonlinear Oscillations, Dynamical Systems, and Bifurcations of Vector Fields, Springer, New York (1983).

[17] R. Blesa, J. R. Torregrosa, A. Cordero, J. Bisquert, R. Fenollosa, Hopf criticality

from the static current–voltage curve in a memristive oscillator model, arXiv:2612.07184 (2026).

[18] L. Gammaitoni, P. Hänggi, P. Jung, F. Marchesoni, Stochastic resonance, Rev. Mod. Phys. 70, 223–287 (1998).

[19] J. K. Douglass, L. Wilkens, E. Pantazelou, F. Moss, Noise enhancement of information transfer in crayfish mechanoreceptors by stochastic resonance, Nature 365, 337–340 (1993).

[20] V. Ntinas, A. Rubio, G. C. Sirakoulis, E. S. Aguilera, M. Pedro, A. Crespo-Yepes, J. Martin-Martinez, R. Rodriguez, M. Nafria, Power-efficient noise-induced reduction of ReRAM cell’s temporal variability effects, IEEE Trans. Circuits Syst. II 68, 1378–1382 (2021).

[21] P. Belleri, J. Pons i Tarrés, I. McCulloch, P. W. M. Blom, Z. M. Kovács-Vajna, P. Gkoupidenis, F. Torricelli, Unravelling the operation of organic artificial neurons for neuromorphic bioelectronics, Nat. Commun. 15, 5350 (2024).

[22] D. Khodagholy, T. Doublet, P. Quilichini, M. Gurfinkel, P. Leleux, A. Ghestem, E. Ismailova, T. Hervé, S. Sanaur, C. Bernard, G. G. Malliaras, In vivo recordings of brain activity using organic transistors, Nat. Commun. 4, 1575 (2013).

# Supporting Information. The oscillator hydra: collective frequency memory near the Hopf threshold

**Juan Bisquert**

Instituto de Tecnología Química (ITQ), Consejo Superior de Investigaciones Científicas-Universitat Politècnica de València, 46022, Valencia, Spain.

Email: jbisquer@itq.upv.es

## Contents

This document contains the derivation of the model from the circuit, the shape of the oscillations, the type of bifurcation, the averaged equations and their stability, the resonance and the limit of stability, the calculation of the minimum input, the distribution of frequencies, a complex input, the tolerance to dispersion and noise, the relation to previous works, and the numerical methods. The equations and figures of the main text are cited as such.

## S1. The oscillator circuit

The oscillator is formed by a capacitor of capacitance $C$, an element with negative resistance, and a slow branch that behaves as an inductor. We denote $V$ the voltage with respect to the operating point. The conservation of current gives

$$C\frac{dV}{dt} = J(V) - I + I_{in} \tag{S1}$$

where $J$ is the current supplied by the negative resistance, $I$ is the current in the slow branch, and $I_{in}$ is the external input. The slow branch follows the equation

$$\tau\frac{dI}{dt} = \frac{V}{R} - I \tag{S2}$$

where $\tau$ is its time constant and $R$ is its resistance. By Eq. S2 the current follows the voltage with a delay, and this is the inductive behaviour.

For a symmetric current-voltage curve, the expansion around the operating point is

$$J(V) = GV + g_3V^3 - g_5V^5 \tag{S3}$$

where $G$ is the conductance of the negative resistance at the operating point, $g_3$ indicates that the negative resistance becomes stronger when the voltage increases, and $g_5$ represents the saturation at large voltage.

We measure the time in units of $\tau$, the voltage in units of a reference voltage $V_0$, and the current in units of $CV_0/\tau$. The new variables are

$$v = \frac{V}{V_0} \tag{S4}$$

$$x = \frac{\tau I}{CV_0} \tag{S5}$$

The dimensionless input is $\tau I_{in}/(CV_0)$, with the strength $F$, and $T$ is the response time of the reservoir divided by $\tau$. We obtain Eqs. 1 and 2 of the main text, with the coefficients

$$b = \frac{\tau g_3 V_0^2}{C} \tag{S6}$$

$$c = \frac{\tau g_5 V_0^4}{C} \tag{S7}$$

The choice $V_0^2 = g_3/g_5$ gives $b = c$. The natural frequency is determined by the slow branch as

$$\frac{\tau}{RC} = 1 + \omega^2 \tag{S8}$$

The reservoir reduces the conductance of the negative resistance from its initial value $G_0$ to

$$G = G_0 - \frac{C}{\tau} S \tag{S9}$$

and the activity is the excess of the initial conductance over the threshold,

$$\mu = \frac{G_0 \tau}{C} - 1 \tag{S10}$$

If the reservoir responds to the square of the real voltage with a strength $K_V$, the dimensionless strength is

$$K = K_V V_0^2 \tag{S11}$$

The ratio of this strength to the coefficient $b$ is

$$\frac{K}{b} = \frac{C K_V}{\tau g_3} \tag{S12}$$

which does not depend on the reference voltage. The regime of the network is thus determined by the physical properties of the devices and of the reservoir. All the results are given in dimensionless units, and the values of the parameters are chosen to show the different regimes.

A possible physical realization of Eq. 3 of the main text is a shared reservoir of ions. We denote $\Delta N_i$ the number of ions transferred from the oscillator $i$ to the reservoir, with respect to the state of rest. The state of the reservoir is $S = \alpha \Delta N_R$, where $\Delta N_R$ is the sum of all the $\Delta N_i$, and the contribution of each oscillator is $s_i = \alpha \Delta N_i$. The constant $\alpha$ converts the number of ions into the dimensionless change of conductance of Eq. S9. A positive $S$ decreases the activity of the oscillators.

The number of ions in the oscillator at equilibrium depends on the dimensionless voltage as $n = n_0 + n_1 v + n_2 v^2$. In a nearly symmetric oscillation the average of the linear term over a cycle is zero. The quadratic term produces a mean transfer of ions that is proportional to the mean of $v^2$. If the oscillator is nearly full of ions the curve saturates, $n_2 < 0$, and the ions go to the reservoir. We assume that the ions relax with a single time constant $T$. We obtain the phenomenological law

$$T \frac{d s_i}{dt} = K v_i^2 - s_i \tag{S13}$$

with $K = -\alpha n_2$. The state of the reservoir is

$$S = \sum_{i=1}^{N} s_i \tag{S14}$$

and the sum of Eq. S13 for all the oscillators gives Eq. 3. In a closed system the ions gained by the reservoir are equal to those lost by the oscillators. However, the conservation of ions does not determine the values of $K$ and $T$. If $n_2 > 0$ the ions move in the opposite direction, and the feedback is inhibitory only if $\alpha$ is also negative, so that $K$ remains positive. The sign, the magnitude and the time constant of this response must be established for each material or device.

## S2. Shape of the oscillations

We consider one oscillator with a constant distance to the threshold $m = \mu - S$. The nullclines are the lines where one of the variables does not change. From Eqs. 1 and 2 they are

$$x = (1 + m)v + bv^3 - cv^5 \tag{S15}$$

for $dv/dt = 0$, and

$$x = (1 + \omega^2)v \tag{S16}$$

for $dx/dt = 0$. The first one has the shape of an N and the second one is a straight line. In the cases of Figure 2 they cross only at the origin. For $m > 0$ this point is unstable and the trajectory goes to a limit cycle.

The shape of the cycle depends on the value of $m$ with respect to the frequency. If $m$ is small, the amplitude needs a time of about $2/m$ to increase. For $m = 0.1$ this time is 20, while the period is 3.1. The voltage cannot jump in a fraction of the cycle, and $v$ and $x$ rotate at the natural frequency. The limit cycle is close to an ellipse that does not follow the nullcline, and the voltage is nearly sinusoidal (Figures 2a and 2d). For $\mu = 0.1$ the harmonics are 4% of the fundamental component. This is the case of the main text.

If $m$ is large the voltage changes rapidly. The trajectory moves slowly along the outer branches of the N, and it jumps from one to the other (Figures 2b and 2e). This is a relaxation oscillation. For $\mu = 3$ the harmonics increase to 27%, and the frequency decreases from 2.0 to 1.3.

Figures 2c and 2f show the same oscillator of $\mu = 3$ connected to the reservoir. The state $S$ increases until it compensates nearly all the activity, and the oscillator is maintained next to the threshold. The cycle is again an ellipse, with an amplitude 10 times smaller and harmonics of 0.3%. The reservoir thus converts a relaxation oscillator into a sinusoidal one. We obtained the same result in a network of 32 oscillators with $\mu = 3$, which starts from small random voltages and a reservoir at rest. Only one oscillator remains active, with the amplitude 0.17.

## S3. Type of bifurcation

The type of a Hopf bifurcation is given by the sign of the first Lyapunov coefficient $l_1$. It is supercritical if $l_1 < 0$ and subcritical if $l_1 > 0$. Blesa et al. (ref 17 of the main text) showed that $l_1$ can be obtained from the static current-voltage curve. We apply the same method to our model. At the threshold and without input, Eq. 1 has the form

$$\frac{dv}{dt} = f(v) - x \tag{S17}$$

where $f(v)$ is the current-voltage curve of the negative resistance in dimensionless units. Since the nonlinearity depends only on $v$, the general formula (ref 16 of the main text) is reduced to

$$l_1 = \frac{1}{16}\left[f''' + \frac{(f'')^2}{\omega^2}\right] \tag{S18}$$

where $f''$ and $f'''$ are the second and the third derivatives of the curve at the operating point. For the symmetric curve of the main text, $f = v + bv^3 - cv^5$, the second derivative is zero and the third one is $6b$. Hence

$$l_1 = \frac{3b}{8} \tag{S19}$$

and the type of bifurcation is determined by the sign of $b$.

If the curve is not symmetric, the second term of Eq. S18 is always positive and it favours the subcritical bifurcation. We verified this result by numerical integration for $\omega = 2$ and a second derivative equal to 2. Equation S18 predicts the change of type when the third derivative is $-1$. In the simulation a small oscillation decays for $-1.2$ and grows for $-0.84$.

## S4. Averaged equations and stability

We consider the slow variation of an oscillation $v = A\cos(\omega t + \theta)$, where $\theta$ is the phase. The average over a cycle of the nonlinear terms gives

$$\frac{dA}{dt} = \frac{1}{2}\left(\mu - S + \frac{3b}{4}A^2 - \frac{5c}{8}A^4\right)A \tag{S20}$$

and with $q = A^2$ we obtain Eq. 6. The average is valid if the amplitude changes little in a cycle and the ripple of $S$ is small. The factor $1/2$ in Eq. 7 is the average of the square of a sinusoidal voltage.

For one active oscillator we write small perturbations $\delta q$ and $\delta S$ of the stationary state. The linear equations are

$$\frac{d\delta q}{dt} = L\,\delta q - q\,\delta S \tag{S21}$$

$$T\frac{d\delta S}{dt} = \frac{K}{2}\delta q - \delta S \tag{S22}$$

with $L$ given in Eq. 14. The state is stable if the trace is negative and the determinant is positive. The first condition is

$$L - \frac{1}{T} < 0 \tag{S23}$$

and the second one is

$$\frac{K}{2} - a + 2dq > 0 \tag{S24}$$

The squared amplitude of the network is the solution of Eqs. 10 and 12,

$$q = \frac{1}{2d}\left[a - \frac{K}{2} + \sqrt{\left(a - \frac{K}{2}\right)^2 + 4d\mu}\right] \tag{S25}$$

With this value the left side of Eq. S24 is equal to the square root. This condition is always satisfied, and only Eq. S23 remains, which is Eq. 15. In addition, the silent oscillators require $g > 0$. This is satisfied when $K$ is larger than $2d\mu/a = 0.17$. The maximum value of $L$ is $a^2/8d$, and therefore the amplitude does not pulse for any $K$ if $T < 8d/a^2 = 8.9$.

When the state is stable, a perturbation can decay with slow oscillations. For $K = 10$ and $T = 30$ the solutions of Eqs. S21 and S22 change with time as $e^{\sigma t}$, with $\sigma = -0.0082 \pm 0.0572i$. The period of these oscillations is 110, and they decay with a time constant of 122.

Now we consider $n$ active oscillators of the same amplitude, which is given by Eq. S25 with $nK$ instead of $K$. A perturbation that transfers intensity from one to another does not modify $S$, and it grows with the rate $L$. On the upper branch $L < 0$ and the state is stable. For $K = 0.5$ and two active oscillators we obtain $A = 0.804$ and $S = 0.324$. We confirmed this state in the full model, with natural frequencies 2.0 and 2.6 and equal initial voltages of 0.1. The amplitudes are 0.804 and $S = 0.324$.

On the barrier $L > 0$, and the state with several active oscillators is unstable. This is always the case for $K > K_f$. Indeed Eq. 10 implies that $g$ is not larger than $a^2/4d$, and the total intensity is

$$\sum_{j=1}^{N} q_j = \frac{2(\mu+g)}{K} \tag{S26}$$

which is then smaller than $a/2d$, the end of the upper branch. All the active oscillators are on the barrier, which is the locally unstable branch. In consequence a stable stationary state of the averaged model can contain at most one active oscillator.

## S5. Resonance and response time of the reservoir

Figure S1a shows the gain of a silent oscillator as a function of the frequency of the input. When $K$ increases the resonance becomes higher and narrower. For a constant $S$ the gain at the natural frequency is exactly $1/g$, the width is approximately $g$, and the time to respond is $2/g$. The maximum is slightly displaced. For $K = 50$ it is 325 at the frequency 2.6006, while the gain is 303 at 2.6. The network is therefore more sensitive, more selective, and slower.

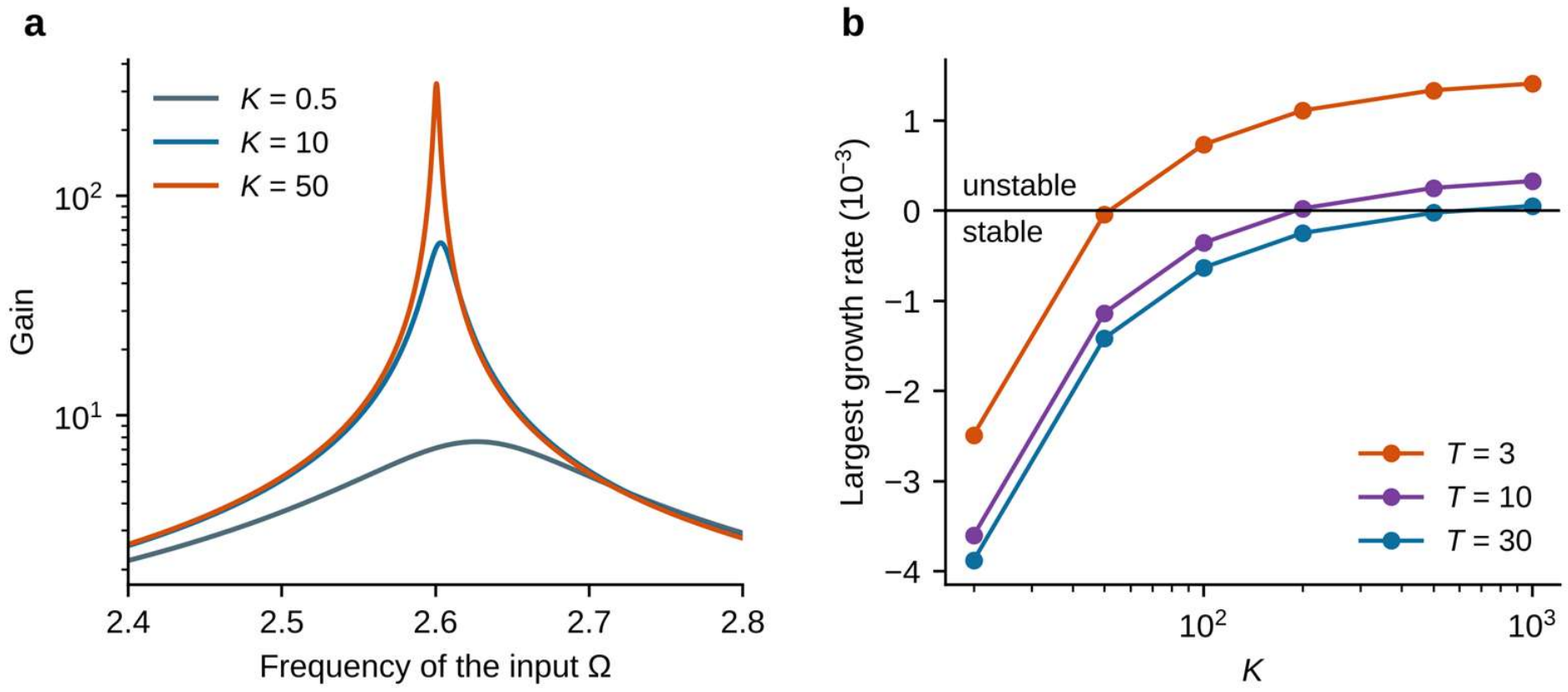

**Figure S1.** Resonance and stability of the silent oscillators. (a) Gain of a silent oscillator of natural frequency 2.6 when the active one has frequency 2.0, for $T = 30$. The gain is the amplitude of the voltage divided by the strength of the input, Eq. 18. (b) Largest growth rate $\lambda$ of a small perturbation of the silent oscillators as a function of $K$, for three response times of the reservoir. The perturbation decays when the growth rate is negative, and it grows when it is positive.

The gain is valid if the silent oscillators do not start by themselves. The state $S$ contains a small ripple at twice the frequency of the active oscillator, because the reservoir does not respond instantaneously. When $g$ is very small this ripple can excite a silent oscillator whose frequency is very close to that of the active one.

We analyze this effect by the Floquet method. We apply a very small perturbation to a silent oscillator, and we calculate the factor $\rho$ by which it is multiplied after one period $P$ of the active oscillator. We take $\rho$ as the spectral radius of the monodromy matrix, which is the largest absolute value of the Floquet multipliers. The perturbation changes with time as $e^{\lambda t}$, where the growth rate is

$$\lambda = \frac{\ln \rho}{P} \tag{S27}$$

If $\lambda$ is negative the perturbation decays, and the oscillator remains silent. If $\lambda$ is positive the perturbation grows, and the oscillator starts without an input.

Figure S1b shows the largest growth rate for an active oscillator of frequency 2.0 and silent frequencies between 1.5 and 4.5. For $T = 30$ the silent oscillators are stable up to $K = 500$ and unstable for $K = 1000$, and for $T = 3$ the limit is close to $K = 50$. The condition of stability of the active oscillator and the reservoir, Eq. 15, must be satisfied independently. A slower reservoir hence permits a closer approach to the threshold, but if it is too slow the amplitude pulses (Figure 5d).

For the network of 32 oscillators with $T = 30$ we calculated the growth rates for each of the 32 possible memories. All of them are stable for $K = 10$ and for $K = 50$.

## S6. Minimum input

We calculate the minimum input that replaces the memory when the input is long. The stored oscillator has the amplitude $A_1$, and a second oscillator receives an input of its natural frequency and has the amplitude $A_2$. We neglect the effect of the input on the stored oscillator, whose frequency is different. In the stationary state the stored oscillator satisfies Eq. 10,

$$g = aA_1^2 - dA_1^4 \tag{S28}$$

In the second one the input compensates the losses,

$$F = (g - aA_2^2 + dA_2^4)A_2 \tag{S29}$$

For a small amplitude this is Eq. 17. The stationary reservoir gives

$$A_1^2 + A_2^2 = \frac{2(\mu+g)}{K} \tag{S30}$$

These equations determine $F$ as a function of $A_2$. The input increases with $A_2$ up to a maximum, and then it decreases. If the input is larger than the maximum there is no state in which the two oscillators coexist, and the new one replaces the stored one. The line of Figure 9c is this maximum, calculated numerically.

For large $K$ the amplitudes are small and $g$ is much smaller than $\mu$. We neglect the terms of $d$, and we denote $A$ the amplitude of the stored oscillator before the input, with $A^2 = 2\mu/K$ and $g = aA^2$. Equations S28 to S30 are reduced to

$$F = aA_2(A^2 - 2A_2^2) \tag{S31}$$

The maximum is obtained when the amplitude of the new oscillator is

$$A_2 = \frac{A}{\sqrt{6}} \tag{S32}$$

and by substitution in Eq. S31 we obtain Eq. 22. The new oscillator must therefore reach 0.41 of the initial amplitude of the stored one. The input is smaller than the value $0.41Ag$ that is expected from Eq. 17, because the stored oscillator decreases and helps the new one.

The simulations confirm the theory for an input of duration 8000 (Figure 9c). The difference is 2% for $K = 10$ and 17% for $K = 50$, and it increases with $K$ because the response becomes slower. For a duration of 1000 the minimum input is larger, by 15% for $K = 10$ and by a factor of 2.3 for $K = 50$.

## S7. Distribution of frequencies

The frequencies that the network can remember are the natural frequencies of its oscillators. Figure S2a shows the amplitudes of the 32 oscillators for $K = 10$, before the input, at the end of the input and after it. The active oscillator changes from the stored frequency to that of the input, and the neighbours do not remain active.

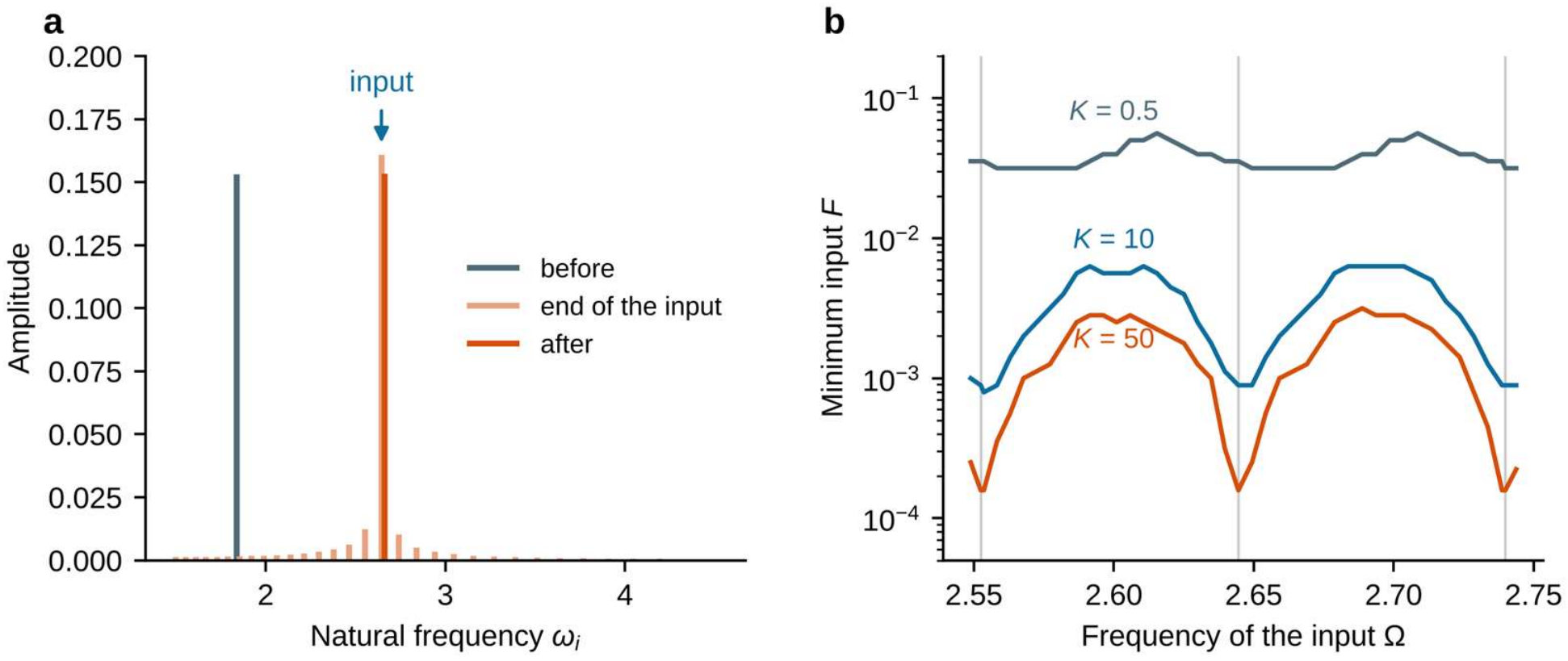

**Figure S2.** Distribution of frequencies. (a) Amplitude of the 32 oscillators for $K = 10$ and an input of strength 0.002 and duration 1000. The bars are slightly displaced for clarity. (b) Minimum input that replaces the stored frequency as a function of the frequency of the input, for a duration of 1000. The memory is replaced if one of the two nearest oscillators remains active. The vertical lines are the natural frequencies.

Figure S2b shows the minimum input as a function of its frequency. For $K = 0.5$ it depends weakly on the frequency. For $K = 10$ and $K = 50$ the resonance is narrower than the separation between oscillators, and the input must be stronger if its frequency is between two natural frequencies. At the middle point the minimum input for $K = 10$ is 0.006, which is still 8 times smaller than for $K = 0.5$. A uniform sensitivity is obtained when the separation between natural frequencies is similar to $g$, and this relates the number of oscillators to the strength of the reservoir.

## S8. Response to a complex signal

The signal of Figure 11 is formed by a melody of six notes with $F = 0.1$, a second voice of 60% of this strength, and a noise of rms value 0.05 with frequencies between 1 and 6. Each note lasts 100 units of time. The coupled network has $K = 0.5$, $\mu = 0.1$ and $T = 3$. The independent oscillators have $K = 0$ and $\mu = -0.15$, a value at which the silent state and the active state are both stable.

We repeated the calculation for 40 melodies, which contain 240 notes. A note is identified if the oscillator of largest amplitude at the end of the note is within 6% of the frequency of the melody. A bank of passive resonators, without nonlinear terms and with $\mu = -0.14$, identifies 93% of the notes, the same as the network. The reservoir does not improve the identification, but the network performs the selection by itself and it maintains one frequency when the signal stops.

## S9. Dispersion and noise

A small distance to the threshold requires that the oscillators have a similar activity. If the activities $\mu_i$ are different, the distance of a silent oscillator to its own threshold is

$$g_i = g - (\mu_i - \mu_w) \tag{S33}$$

where $\mu_w$ is the activity of the active oscillator and $g$ is its own value of $S - \mu_w$. If the excess of activity of one of them is larger than $g$, it starts by itself and it replaces the memory. The tolerance is thus determined by $g$, and it decreases when the number of oscillators increases.

Figure S3a shows the effect of a random dispersion of $\mu$ with a normal distribution. All the memories are maintained for a dispersion of 20% of $\mu$ when $K = 0.5$, of 3% when $K = 10$, and of 1% when $K = 50$.

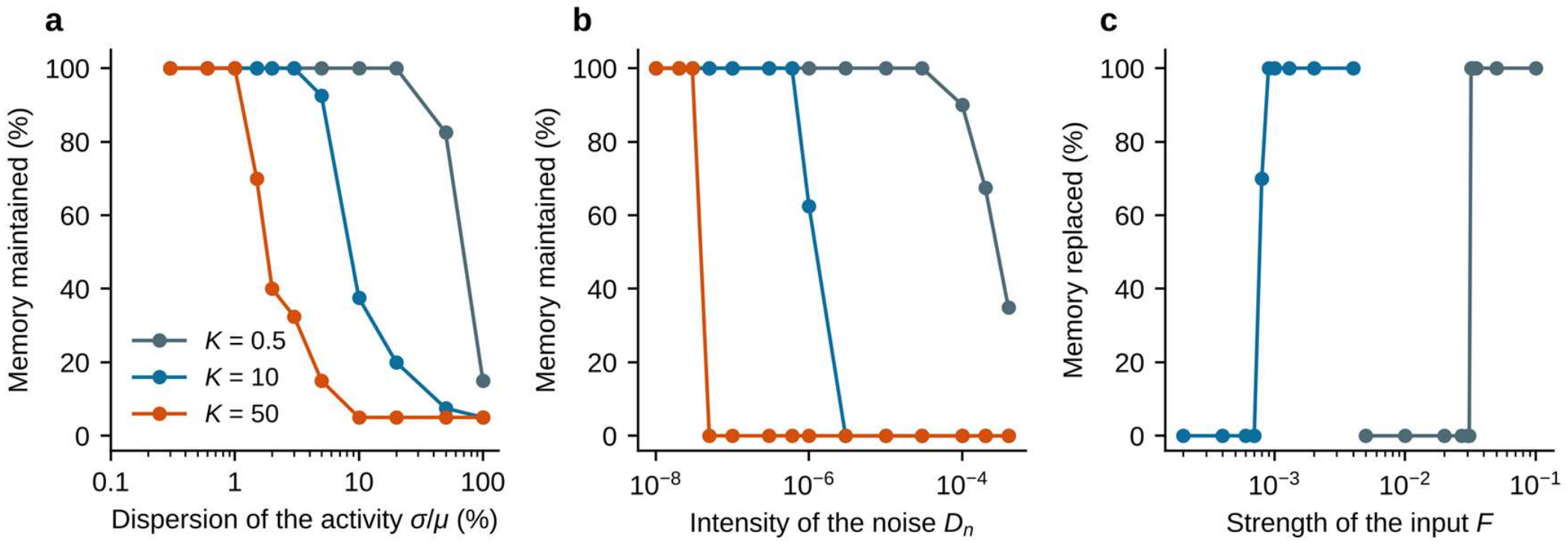

**Figure S3.** Tolerance of the memory in a network of 32 oscillators, with 40 cases for each point. (a) Effect of a random dispersion of the activity, expressed as the standard deviation $\sigma$ relative to $\mu$. (b) Effect of the noise. The memory is maintained if the initial oscillator still has the largest amplitude at time 12000, and at most one other oscillator has more than 5% of its intensity. (c) Replacement of the memory by an input of duration 1000 in the presence of noise of intensity $10^{-7}$, for $K = 0.5$ and $K = 10$.

Noise also excites the silent oscillators (Figure S3b). All the memories are maintained for a noise intensity of $3 \times 10^{-5}$ when $K = 0.5$, of $6 \times 10^{-7}$ when $K = 10$, and of $3 \times 10^{-8}$ when $K = 50$. A result of 40 cases out of 40 indicates a probability larger than 91%, with a confidence of 95%.

The amplitude of the noise in a silent oscillator is obtained from the linear part of Eqs. 1 and 2 with a constant $S$. The stationary average of the squared voltage is

$$\langle v^2 \rangle = \frac{D_n(1+\omega^2+g)}{g(\omega^2+g)} \tag{S34}$$

For small $g$ it increases as $1/g$, while the square of the response to a signal, $A_s^2/2$, increases as $1/g^2$ by Eq. 17. The ratio of the two is Eq. 24. In the input, the average square of the noise in an interval of frequencies $\Delta\omega$ is

$$\langle n^2 \rangle = \frac{2D_n\Delta\omega}{\pi} \tag{S35}$$

For the band of the network, between 1.5 and 4.5, and the noise $8 \times 10^{-7}$ of Figure 10, the rms value is 0.0012, and that of the signal of strength 0.0007 is 0.0005.

In Figure S3c we apply an input to a network with noise of intensity $10^{-7}$. Without the input the memory is maintained in all the cases, both for $K = 0.5$ and for $K = 10$. The input replaces the memory in all the cases when its strength is 0.032 for $K = 0.5$, and 0.0009 for $K = 10$. With the same noise the strong reservoir hence responds to an input 35 times weaker. If the noise is larger than $10^{-6}$ only the weak reservoir maintains the memory.

## S10. Relation to previous works

The elements of our network are known separately. Table S1 summarizes the closest works and the difference with the present paper. The numbers in brackets are the references of the main text, and those with S are at the end of this document.

**Table S1.** Relation to previous works.

| Work | Result | Difference with this work |
| --- | --- | --- |
| Multimode circuits, Edson [4], Aumann [5] | Memory of one frequency. In [4] a strong input is needed to change it while the system oscillates | The silent oscillators are close to the threshold, and a weak input is sufficient |
| Lasers, Lamb [6], Zhukovsky et al. [S1], Pérez et al. [7] | Competition of modes by a common gain, and switching by a pulse | Subcritical oscillators, and a reservoir with its own response time |
| Oscillator with adaptive frequency, Righetti et al. [S2] | The frequency changes to that of the input and it is retained | Selection of one oscillator in a set of fixed frequencies |
| Hearing, Camalet et al. [8], and groups of oscillators, Gomez et al. [10] | Sensitivity close to a Hopf bifurcation, by self-adjustment or by coupling | The oscillator that stores the memory adjusts all the others |
| Oscillating media with global feedback, Golovin and Nepomnyashchy [13], Rotstein et al. [S3] | Localized oscillations maintained by a global control | Separate oscillators of different frequencies. Response to a weak input |
| Bistable electrodes, Salman et al. [14] | At constant total current, at most one electrode is in the unstable state | The elements oscillate, and the state is a memory of frequency |
| Self-organized bistability, di Santo et al. [15] | A resource exhausted by the activity produces cycles | The reservoir relaxes, and the state can be stable |

The work of Edson [4] is the closest one in its purpose, and Table S2 compares the two mechanisms.

**Table S2.** Comparison with the frequency memory of Edson [4].

| Property | Edson | This work |
| --- | --- | --- |
| Origin of the competition | Instantaneous limiter shared by the modes | Reservoir with its own dynamics, and local nonlinearity of each oscillator |

| Property | Edson | This work |
| --- | --- | --- |
| State of the other modes | Strongly suppressed | Silent, but sensitive |
| Selectivity | Discrimination by the amplitude | Proximity to the Hopf threshold |
| Time scale of the coupling | Each cycle of the oscillation | Relaxation of the reservoir, during many cycles |
| Change of the stored frequency | Strong signal during the oscillation, or weak signal at the start from rest | Weak signal during the oscillation, for a strong reservoir in the stable regime |

In the oscillator of Edson an instantaneous limiter is shared by all the modes. The loss of the large signal is smaller than that of a small signal, and the active mode keeps the others suppressed. He looked for a discrimination as large as possible. He discarded a limiter that responds to the average amplitude, since it treats all the modes equally and only the mode of largest gain would remain.

Our reservoir responds to the average intensity, and the discrimination is obtained from the local nonlinearity of each oscillator. The active oscillator has a positive contribution $aA^2$ to its rate of growth, which is absent in the silent ones. The distance of the silent oscillators to the threshold is given by Eq. S28. It is reduced by a strong reservoir, and the difference is sufficient to maintain the memory while the silent oscillators remain sensitive.

The relation with the lasers can be obtained from the averaged equations. If the reservoir responds without delay, $S$ is eliminated from Eqs. 6 and 7 and we obtain

$$\frac{dq_i}{dt} = \left[\mu - \left(\frac{K}{2} - a\right) q_i - \frac{K}{2} \sum_{j \neq i} q_j - d q_i^2\right] q_i \tag{S36}$$

Each oscillator is limited by its own intensity, with the coefficient $K/2 - a$, and by that of the others, with the coefficient $K/2$. The second one is larger if $a > 0$, and this is the condition for the selection of a single mode in a laser. When $K$ increases the two coefficients become similar. The selection is weaker, and the memory is easier to replace. In our network the difference $a$ is provided by the subcritical bifurcation, and the response time of the reservoir adds the condition of Eq. 15.

The ratio of the effect of the others to the own effect, for small amplitude and $K > 2a$, is

$$r = \frac{K}{K - 2a} \tag{S37}$$

The memory requires $r > 1$. The value is 1.18 for $K = 10$ and 1.03 for $K = 50$. The same quantity can be calculated for a limiter that is shared by the oscillations. If two signals of amplitudes $A_1$ and $A_2$ and different frequencies are added in a cubic element, the component of $v^3$ at the first frequency is

$$[v^3]_1 = \frac{3}{4} A_1^3 + \frac{3}{2} A_1 A_2^2 \tag{S38}$$

The effect of the other signal is twice the effect of the own amplitude. Hence $r = 2$ for a cubic law.

Edson analyzed a limiter that cuts the signal at a voltage $V_c$ [4]. For a large signal of amplitude $A > V_c$ and a weak signal of another frequency, the fractions that are transmitted are

$$\gamma_L = \frac{2}{\pi}(\theta_c + \sin\theta_c \cos\theta_c) \tag{S39}$$

$$\gamma_s = \frac{2\theta_c}{\pi} \tag{S40}$$

where $\sin\theta_c = V_c/A$. For $A = 1.25V_c$ the large signal retains 90% of its amplitude and the weak signal 59%. This difference keeps the other modes suppressed.

## S11. Numerical methods

Equations 1 to 3 are integrated by the Runge-Kutta method of fourth order, with a time step of 0.02 for three oscillators and 0.04 for the network of 32 oscillators, and 0.01 for the periodic state. In the network the natural frequencies are $1.5 \times 3^{i/31}$, with $i$ from 0 to 31. The initial voltage of the active oscillator is 0.1, those of the silent oscillators are random with a standard deviation of 0.001, and the initial currents and $S$ are zero. In Figures 9 and 10 the input starts at time 3000. The result of Figure 10c is taken at time 6000. The periodic state of Figure 8 and Figure S1 is obtained by integration until the stationary oscillation is reached, and the gain is calculated from the linear equations of a silent oscillator along this periodic state.

In Figure 9c the minimum input is obtained by bisection, with a precision better than 1%. The memory is replaced if the new oscillator has the largest amplitude after the input and a waiting time of at least 1500. In Figure S2b the strength of the input is increased in steps of 12% until the stored frequency is replaced.

The harmonics of Figure 2 are the square root of the sum of the squared components of the spectrum of the voltage at multiples of the fundamental frequency.

In Figure 6 the initial voltages are random, with a standard deviation of 0.001, the reservoir is at rest and the noise has the intensity $10^{-8}$. In the drawing each ion represents 0.03 units of $S$, and the number of ions is rounded to an integer.

The recovery of the network after the removal of the active oscillator is calculated with 32 oscillators and 100 different initial conditions, without input. The oscillator of largest amplitude is removed at time 3000, and the final state is taken at time 7000. In the removal the voltage and the current of this oscillator are set to zero and its equations are no longer integrated, so that it does not contribute to Eq. 3. The state $S$ is continuous, and the variables of the other oscillators are not modified. The noise of intensity $10^{-8}$ is applied to all of them during the whole simulation, before and after the removal, and it maintains the small amplitudes from which the silent oscillators grow. An oscillator is considered active if its intensity is more than 5% of the largest one. For $K = 10$ there is one active oscillator in the 100 cases, before and after the removal, with the amplitude 0.153. For $K = 0.5$ there is only one in 14 cases before the removal and in 74 cases after it.

The noise is an additional white term in Eq. 1, with increment $\sqrt{2D_n dt}$ multiplied by a normal random number, where $D_n$ is its intensity. It is added after each step, and it is independent in each oscillator. With half the time step the number of maintained memories changes from 25 to 30 of 40 for $K = 10$ and $D_n = 10^{-6}$, and it is the same, 40, for $6 \times 10^{-7}$. For Figure 10c with the strength 0.0007 and the noise $8 \times 10^{-7}$, half the time step gives 97 correct cases of 100 instead of 93, and a noise that is common to all the oscillators gives 96. In both calculations all the memories are maintained without input. The simulation codes and the data of all the figures are available at Zenodo, https://doi.org/10.5281/zenodo.25787737, with one folder for each figure.

## References

[S1] S. V. Zhukovsky, D. N. Chigrin, A. V. Lavrinenko, J. Kroha, Switchable lasing in multimode microcavities, Phys. Rev. Lett. 99, 073902 (2007).

[S2] L. Righetti, J. Buchli, A. J. Ijspeert, Dynamic Hebbian learning in adaptive frequency oscillators, Physica D 216, 269–281 (2006).

[S3] H. G. Rotstein, N. Kopell, A. M. Zhabotinsky, I. R. Epstein, Canard phenomenon and localization of oscillations in the Belousov–Zhabotinsky reaction with global feedback, J. Chem. Phys. 119, 8824–8832 (2003).